\documentclass{IEEEoj}
\usepackage{cite}
\usepackage{amsmath,amssymb,amsfonts}
\usepackage{algorithmic}
\usepackage{graphicx,color}
\usepackage{textcomp}
\newcounter{MYtempeqncnt}
\newtheorem{theorem}{Theorem}

\newtheorem{lemma}{Lemma}

\newtheorem{corollary}{Corollary}

\def\BibTeX{{\rm B\kern-.05em{\sc i\kern-.025em b}\kern-.08em
    T\kern-.1667em\lower.7ex\hbox{E}\kern-.125emX}}
\AtBeginDocument{\definecolor{ojcolor}{cmyk}{0.93,0.59,0.15,0.02}}
\def\OJlogo{\vspace{-4pt}\hskip-4pt\includegraphics[height=18pt]{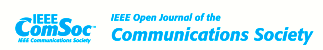}}
\begin{document}
\receiveddate{XX Month, XXXX}
\reviseddate{XX Month, XXXX}
\accepteddate{XX Month, XXXX}
\publisheddate{XX Month, XXXX}
\currentdate{26 March, 2026}
\doiinfo{OJCOMS.2024.011100}
\UseRawInputEncoding
\title{Performance Analysis of FAS Assisted NOMA Communication Networks}

\author{Xinwei~Yue\IEEEauthorrefmark{1} \IEEEmembership{(Senior Member, IEEE)}, Binfan Yang\IEEEauthorrefmark{1} \IEEEmembership{(Graduate Student Member, IEEE)},\\
 Xianli Gong\IEEEauthorrefmark{2} \IEEEmembership{(Member, IEEE)}, Hongxu Jin\IEEEauthorrefmark{3} , Chunyu Pan\IEEEauthorrefmark{1} \IEEEmembership{(Member, IEEE)},\\
  Peng Yang\IEEEauthorrefmark{4} \IEEEmembership{(Member,~IEEE)}, AND Zhiping Lu\IEEEauthorrefmark{5}}
\affil{College of Information and Communication Engineering, Beijing Information Science \& Technology University, Beijing 102206, China}
\affil{School of Information Engineering, North China University of Water Resources and Electric Power, Zhengzhou 450046, China}
\affil{School of Information Engineering, Zunyi Normal University, Zunyi 563006, China}
\affil{School of Electronic and Information Engineering, Beihang University, Beijing 100191, China}
\affil{State Key Laboratory of Wireless Mobile Communications (CICT), Beijing 100191, China}
\corresp{CORRESPONDING AUTHOR:  Xianli Gong (e-mail: gongxianli@ncwu.edu.cn).}
\authornote{This work was supported in part by the Open Project Program of State Key Laboratory of CNS/ATM(No.2025B12), and in part by the Guizhou Provincial Science and Technology Plan Project under Grant [2023] Generally256, and in part by the High Level Talent Scientific Research Launch Project of North China University of Water Resources and Electric Power under Grant 202311010, and in part by Qin Xin Talents Cultivation Program of Beijing Information Science $\&$ Technology University.}

\begin{abstract}
Fluid antenna system (FAS) has attracted widespread attention as a cost-effective technological solution to enhance link reliability via dynamic antenna port selection. This paper investigates the integration of FAS into non-orthogonal multiple access (NOMA) networks where a couple of users equipped with fluid antenna are randomly distributed within a circle. To evaluate the performance of FAS-NOMA networks, we derive approximate outage probability and ergodic data rate expressions of non-orthogonal users. Based on these asymptotic results, the diversity orders of users are related with the number of ports and the length of FAS, while the high signal-to-noise ratio slopes are constant. In addition, the delay-constrained and latency-tolerant throughputs of FAS-NOMA networks are surveyed by selecting the optimal antenna port. Simulation results demonstrate that: 1) The outage behaviors of FAS-NOMA networks are superior to that of traditional antenna system (TAS) based NOMA and orthogonal multiple access (OMA) networks; 2) FAS-NOMA networks are capable of attaining the higher ergodic data rates than FAS-OMA and TAS-OMA networks; and 3) With the number of fluid antenna ports and FAS length increasing, the performance of FAS-NOMA networks is significantly enhanced.
\end{abstract}


\maketitle

\section{INTRODUCTION}
\IEEEPARstart{A}{s} fifth-generation networks enter the phase of widespread deployment, early-stage research has already commenced on the core physical-layer techniques tailored for six-generation (6G) communications\cite{10054381,xiao2024space}.
Flexible antenna technologies have been instrumental in enhancing spectral efficiency and reliability in communication systems \cite{yu2026intelligent}. Serving as a groundbreaking and highly adaptable framework, fluid antenna systems (FAS) effectively circumvent the fundamental spatial limitations restricting conventional wireless infrastructures. The superiority of this architecture and its resulting performance gains have been extensively confirmed by existing studies \cite{fifteen10753482,twtfif9264694}. The pivotal concept of FAS, as described in \cite{sixteen11175437}, lies in the continuous spatial shifting of the effective radiating position by moving a conductive fluid medium within a confined space, thereby dynamically adapting to variations in the wireless channel. The basic concept of FAS was introduced in \cite{twtfor10146274}, showing that port switching within a confined space yields significantly higher spatial diversity than fixed-antenna systems. \\
\indent Incorporating FAS into telecommunication architectures represents a primary focal point for scholarly and corporate developers today \cite{sevente9982508}. A comprehensive overview of FAS was presented in \cite{Eteng2025FluidAntenna}, which clarifies the operating principles of fluid antennas and shows their advantages over conventional fixed-antenna architectures. From an analytical perspective, the reliability and spatial diversity achievable by FAS setups were rigorously evaluated in \cite{twtseven111}, which brought to light the underlying performance boundaries across varying spatial correlation scenarios. To further capture port interdependence, the authors of \cite{twteight10678877} employed a Gaussian copula framework to establish exact analytical models for the system's outage behavior alongside other key performance metrics. A sequential Bayesian framework was formulated in \cite{thirone10571302} for elevating FAS channel tracking fidelity. The necessity of spatial oversampling for accurate FAS channel reconstruction was demonstrated in \cite{thirty10751774}, a study elucidating the compromise bridging exact recovery and sounding overhead. Moreover, channel gain map estimation methods based on scatterer and virtual-scatterer models provide effective tools for acquiring location-dependent large-scale channel knowledge from limited measurements \cite{Sun2025CGM,Sun2026CGM3D}.
As a further advance, the authors of \cite{Tong2025DesignsAC} described the fundamental operating principles of FAS, including configuration strategies, position-switching mechanisms, and dynamic radiation pattern control. A comparative study between conventional fixed antennas and FAS was presented in \cite{ninteen10188603}, where the advantages of FAS in terms of channel plasticity, fade resistance, and spatial utilization efficiency were highlighted. Moreover, recent survey such as \cite{twenty11175437} further explored the potential of multi-antenna fluidic architectures and movable multi-point radiation elements for high-rate and highly robust communication scenarios. Focusing on beamforming design, the authors in \cite{thirthirXu2025FluidAntennaBeamforming} studied a unified port-selection framework of FAS by invoking narrow and broad beam synthesis.\\
\indent The existing studies have advanced our understanding of FAS architectures and their operational principles. Beyond this, the synergistic deployment of FAS across varied telecommunication architectures remains widely studied \cite{forty11,forty12,Hong_2025}. The integration of FAS into reconfgurable intelligent surface assisted wireless networks was surveyed in \cite{forty11}, demonstrating performance gains in multiuser scenarios. By co-optimizing the spatial locations of fluid antennas and the beamforming vectors, the research in \cite{forty12} demonstrated substantial enhancements in the sensing quality of integrated sensing and communication systems. Furthermore, the authors of \cite{Hong_2025} applied FAS into wideband communication systems for the purpose of boosting achievable rates. Additionally, a fluid antenna-assisted index modulation scheme was proposed in \cite{forty13} for reconfigurable intelligent surfaces (RIS)-aided mmWave transmission, achieving higher spectral efficiency and lower hardware complexity. At the application level, the study in \cite{11305158} shows that jointly optimizing FAS with an absorptive RIS markedly improves the covert rate in near-field communications, even with co-located receiver and eavesdropper.\\
\indent By delivering exceptional bandwidth yields and enabling ubiquitous device integration, non-orthogonal multiple access (NOMA) stands out as a leading transmission paradigm for upcoming 6G telecommunication standards \cite{forty18,9806417}. To concurrently boost target detection precision and data transmission robustness, the study in \cite{forty16} conceptualized a near-field ISAC framework empowered by an active simultaneous transmitting and reflecting surface (ASTARS). Furthermore, the authors of \cite{forty17} presented a perspective on next-generation multiple access for IMT-2030, where three key features of NOMA-assisted next generation multiple access. Contrasting conventional active or passive RIS-OMA topologies, \cite{forty19} validates that ARIS-empowered NOMA architectures uniquely guarantee enhanced connection reliability alongside superior energetic sustainability. From a security perspective, the outage performance of NOMA networks in the presence of eavesdroppers was analyzed in \cite{ele10185552}. More recently, the authors of \cite{tw10910054} investigated semi-grant-free NOMA networks assisted by simultaneously transmitting and refracting surfaces, considering both perfect and imperfect SIC conditions. ASTARS were further applied to NOMA-based covert communication systems in \cite{thirteen}, where analytical derivations and experimental validations were conducted under cascaded Rician channels. In the context of satellite communications, NOMA was introduced in \cite{forteen10818502} as an effective solution for wide coverage and uneven user distribution scenarios. Recent studies have begun to explore the joint design of FAS and NOMA, which are surveyed in the following paragraphs.\\
\indent Motivated by the benefits of NOMA, recent studies have extended its integration with flexible antenna technologies to FAS, aiming to enhance adaptive and spatially flexible user access \cite{thirtfor10750660,thirtfif11106811,thirsix11184593}. In \cite{thirtfor10750660}, the authors proposed a novel FAS-NOMA framework for non-terrestrial communication systems, synergistically coordinating discrete spatial positions and energy distribution to achieve peak aggregate throughput. This work was extended in \cite{thirtfif11106811}, where the outage probability of FAS-NOMA systems were analyzed under imperfect SIC condition. Reference \cite{forty15} integrates FAS into OMA and NOMA topologies, coupling spatial position tuning with energy distribution to elevate sum-rates, proving superiority over optimal TAS even lacking link condition knowledge at the source.The authors of \cite{thirnine10855346} engineered a combined allocation scheme encompassing rapid channel variations and distance-dependent shadowing, securing distinct improvements across FAS-NOMA topologies. In the uplink scenario, power allocation strategies for FAS-NOMA were analyzed in \cite{thireight10770357}, where reduced outage probability and improved sum-rate performance were reported. Furthermore, the integration of FAS with RIS in NOMA systems was investigated in \cite{thirsix11184593}, highlighting the benefits of RIS assistance in enhancing coverage and system capacity. 

\subsection{Motivation and Contributions}
While the above significant research works have laid an essential foundation for understanding the applications of FAS-NOMA in wireless communications, the impact of random user locations on system performance has not yet been sufficiently investigated. Specifically, the authors in \cite{forty15} mainly focus on optimization-oriented designs and closed-form solutions, while the performance analysis in terms of key metrics has not been thoroughly investigated for FAS-assisted OMA and NOMA networks.
On the other hand, although the authors in \cite{forty20} primarily investigated the outage probability of FAS-RIS-NOMA networks, other critical performance metrics such as the asymptotic diversity order and ergodic rate and the impact of user spatial randomness, as characterized by stochastic geometry models, were not addressed.
Motivated by prior advancements, the present study evaluates FAS-NOMA operational metrics by incorporating spatial randomness through stochastic geometric user modeling. Unlike existing works, both the outage probability and ergodic data rate are jointly analyzed to provide a comprehensive performance evaluation. By incorporating the effects of random user locations, spatial correlations, and Nakagami-$m$ fading, this work offers a more realistic and unified analytical framework for FAS-NOMA networks.
Building upon the preceding rationale, the core contributions of our work entail the following:
\begin{enumerate}
  \item We deduce the approximate outage probability expressions for both the near user and the far user in spatially correlated FAS-NOMA networks over Nakagami-$m$ fading channels, where the spatial correlations are characterized via Gaussian copula modeling. By leveraging stochastic geometry tools, we further calculate the asymptotic outage probability and then obtain the diversity orders of the near user and far user. We observe that the diversity orders of the near user and far user are related to the FAS parameters.

  \item We compare the outage behaviors of the near user and far user for FAS-NOMA with FAS-OMA. We further confirm that the outage probability of FAS-NOMA is superior to that of FAS-OMA and conventional TAS-NOMA systems. As the port count $K$ and fluid antenna size $W$ increase, the FAS-NOMA networks are able to achieve the enhanced outage performance. Furthermore, we reveal that expanding the user distribution radius induces a horizontal performance shift due to severe large-scale path loss, but strictly preserves the spatial diversity order.

  \item We derive the asymptotic expressions of ergodic rate for the near user and far user in FAS-NOMA networks. In high signal-to-noise ratio (SNR) conditions, we directly provide approximate expressions for the ergodic data rate. Based on analytical results, the high SNR slopes of ergodic data rate for the near user and far user are achieved. We confirm that the ergodic data rate of FAS-NOMA is fundamentally superior to that of FAS-OMA; specifically, while the near user's rate grows unboundedly, the far user suffers from an interference-limited throughput ceiling, leading to an interesting crossing phenomenon with FAS-OMA at high SNRs.

  \item We evaluate the system throughput of FAS-NOMA networks in both delay-constrained and latency-tolerant sending mode. In delay-constrained mode, the system throughput of FAS-NOMA is superior to that of FAS-OMA and conventional TAS-NOMA systems at high SNRs. In latency-tolerant mode, the system throughput of FAS-NOMA outperforms that of FAS-OMA.
\end{enumerate}
\subsection{Organization}
The remaining discourse unfolds into the following sections. We formulate the FAS-NOMA system model in Section II. Section III quantifies the outage performance and delay-constrained throughput. Section IV examines the user ergodic rates and latency-tolerant throughput. Simulation outcomes are analyzed in Section V, and Section VI summarizes the paper. Mathematical proofs are collected in the Appendix.
\section{System Model}\label{SYSTEM AND CHANNEL MODELS}
\subsection{Network Descriptions}
We consider a FAS-assisted downlink NOMA communication scenario as illustrated in Fig. 1, which consists of a single-antenna base station (BS) and two groups of users equipped with grid-structured fluid antennas. Specifically, the near users in group $A$ are uniformly distributed within a disk of radius $\mathcal{R}_A$ centered at the BS, while the far users in group $B$ are uniformly distributed within an annular region with inner radius $\mathcal{R}_C$ and outer radius $\mathcal{R}_B$, assuming $\mathcal{R}_C \gg \mathcal{R}_A$. 
This disk-and-annulus deployment reflects a typical cell-center/cell-edge NOMA pairing strategy, where near users generally experience stronger large-scale channel conditions while far users suffer from larger path loss. Such a spatial separation naturally provides the channel-gain disparity required for power-domain NOMA, while the stochastic geometry model captures the randomness of user locations within the two service regions. Based on the NOMA scheme, the BS selects one near user $n$ and one far user $f$ for simultaneous communication. Every communication path across the system undergoes frequency-flat block Nakagami-$m$ fading, suffering degradation from additive white Gaussian noise possessing an expected variance of $N_0$.
\begin{figure}[h!]
    \begin{center}
        \includegraphics[width=3.5
        in]{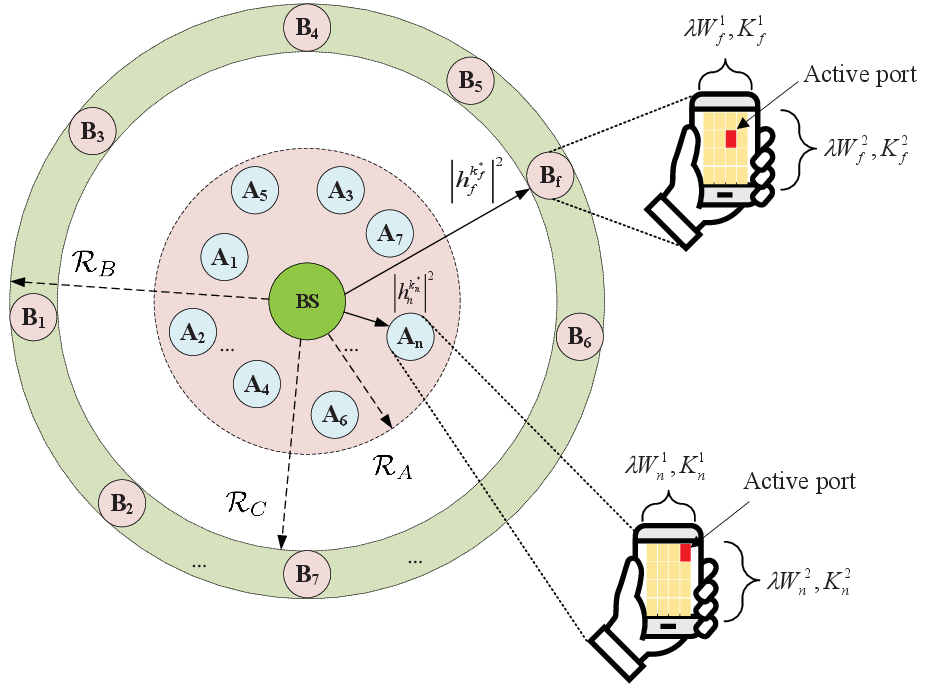}%
        \caption{System moedel of FAS aided NOMA network.}
        \label{NOMA-OMA}
    \end{center}
\end{figure}
\subsection{Signal Model}

In the FAS-NOMA network, we assume that each user $i\in\{n,f\}$ is assigned ${K_i}$ ports. At the $k_i$-th port of user $i$, the received signal is formulated as

\begin{equation}
 y_{{i}}^{{k_{i}}} = \frac{{h_{{i}}^{{k_{i}}}}}{{\sqrt {1 + d_{{i}}^\alpha } }}\left( {\sqrt {{a_{{n}}}{P_S}} {x_{{n}}} + \sqrt {{a_{{f}}}{P_S}} {x_{{f}}}} \right) + w_{_{{i}}}^{{n_{i}}},
 \end{equation}
where $P_S$ represents the BS transmit power, the variables $a_n$ and $a_f$ denote the power-sharing fractions, whereas $x_n$ and $x_f$ are the data symbols intended for users $n$ and $f$. The term  $w_{_{{i}}}^{{n_{i}}}$ corresponds to the additive white Gaussian noise (AWGN) at the
i-th user. The variable $d_i$ denotes the distance from the BS to user $i$, and $1+d_i^\alpha$ represents the corresponding bounded path-loss term, where $\alpha$ is the path-loss exponent. Conventionally, the power coefficients satisfy $a_n < a_f$ and $a_n + a_f = 1$. $h_{n}^{k_{n}}$ and $h_{f}^{k_{f}}$ are denoted as the channel coefficients at the ${k_i}$ port of the user $i$, respectively, corresponding to the channel links from the BS to user ${n}$ and from the BS to user ${f}$. The probability density of the channel power gains $|h_n^{k_n}|^2$ and $|h_f^{k_f}|^2$ is governed by a Gamma profile with parameters $m$ and $\omega_0$. The FAS ports are equidistantly arranged over a one dimensional span measuring $W_l^i$ for $l \in \{1,2\}$, thereby yielding ${K_i} = K_i^1 \times K_i^2$ and ${W_i} = W_i^1 \times W_i^2$. By employing a bijective mapping ${\cal F}(k_i) = (k_i^1, k_i^2)$, the linear index $k_i$ is uniquely associated with its 2D spatial coordinates. The corresponding inverse operation is denoted as ${\cal F}^{-1}(k_i^1, k_i^2)$. The index ${k_i}$ belongs to the set $\left\{ {1, \ldots ,{K_i}} \right\}$, with $k_i^l \in \left\{ {1, \ldots ,K_i^l} \right\}$. Assuming a three dimensional isotropic scattering scenario, the spatial cross-covariance linking any port pair ${k_i}$ and ${\tilde k_i}$ per receiver is formulated as
\begin{equation}
\varpi _{{k_i},{{\tilde k}_i}}^i = {j_0}\left( {2\pi \sqrt {{{\left( {\frac{{k_i^1 - \tilde k_i^1}}{{K_i^1 - 1}}W_i^1} \right)}^2} + {{\left( {\frac{{k_i^2 - \tilde k_i^2}}{{K_i^2 - 1}}W_i^2} \right)}^2}} } \right).
\end{equation} 
\indent The spatial correlation matrix $\mathbf{R}$ is subsequently characterized through the mapping function as
\begin{equation}
{\bf{R}} = \left[ {\begin{array}{*{20}{c}}
{{\varpi _{1,1}}}&{{\varpi _{1,2}}}& \cdots &{{\varpi _{1,K}}}\\
{{\varpi _{2,1}}}&{{\varpi _{2,2}}}& \cdots &{{\varpi _{2,K}}}\\
 \vdots & \vdots & \ddots & \vdots \\
{{\varpi _{K,1}}}&{{\varpi _{K,2}}}& \cdots &{{\varpi _{K,K}}}
\end{array}} \right].
\end{equation}
 \indent The effective signal-to-interference-plus-noise ratio (SINR) for decoding message ${x_{{f}}}$ at user ${f}$ evaluates to 
 \begin{equation}
 {\gamma _{{f}}} = \frac{{{{\left| {h_{{f}}^{k_{{f}}^*}} \right|}^2}{a_{_{{f}}}}\rho }}{{{{\left| {h_{{f}}^{k_{{f}}^*}} \right|}^2}{a_{{n}}}\rho  + 1 + d_{{f}}^\alpha }},
 \end{equation}
Let $\rho = P_{\rm{S}}/N_0$ denote the transmit SNR. For user $i\in\{n,f\}$, the FAS receiver compares the instantaneous channel power gains over all available ports and activates the port with the largest value, whose index is expressed as
\begin{equation}
k_i^*=\arg\max_{1\le k_i\le K_i}\left|h_i^{k_i}\right|^2.
\end{equation}
Accordingly, the channel power gain after FAS port selection is defined as
\begin{equation}
g_{\mathrm{fas},i}=\left|h_i^{k_i^*}\right|^2
=\max_{1\le k_i\le K_i}\left|h_i^{k_i}\right|^2.
\end{equation}
This notation will be used for both the near user and the far user in the subsequent outage and rate analysis.\\
  \indent In the SIC procedure, user $n$ first extracts the message of user $f$ due to its dominant power level. Once user $f$'s interference is mitigated from the superposed signal, SINR at user $n$ for detecting $x_f$ is given by
  \begin{equation}
  {\gamma _{_{{f} \to {n}}}} = \frac{{{{\left| {h_{{n}}^{k_{{n}}^*}} \right|}^2}{a_{{f}}}\rho }}{{{{\left| {h_{{n}}^{k_{{n}}^*}} \right|}^2}{a_{{n}}}\rho  + 1 + d_{{n}}^\alpha }}.
  \end{equation}
  
  After SIC, the SINR achieved for recovering the intended signal at user $n$ evaluates to
  \begin{equation}
  {\gamma _{{n}}} = \frac{{{{\left| {h_{{n}}^{k_{{n}}^*}} \right|}^2}{a_{{n}}}\rho }}{{1 + d_{{n}}^\alpha }}.
  \end{equation}
\subsection{Channel Statistical Properties}
This section characterizes the cumulative distribution function (CDF) for the equivalent channel gains in FAS-NOMA networks. Such statistical knowledge is essential for the subsequent derivation of outage probability and ergodic rate metrics. The equivalent channel of the user $n$, when the random geometric distribution of users is not considered, is determined as : 
\begin{equation}
{F_{{{\left| {h_{{n}}^{{k_{n}}}} \right|}^2}}}\left( r \right) = \frac{{\gamma \left( {m ,\frac{{m r\left( {1 + d_{{n}}^\alpha } \right)}}{{{\omega _0}}}} \right)}}{{\Gamma \left( m  \right)}},
\end{equation}
where $m$ is the shape parameter and $\omega _0$ is the scale parameter. Accordingly, the CDF expression for $g_{i}$ can be formulated as the following
 \begin{align}
{F_{g_{i}}\left( r \right)} &= {\rm{Pr}}\left( {{\rm{max}}\left\{ {F_{{{\left| {h_{{i}}^1} \right|}^2}}, \ldots ,F_{{{\left| {h_{{i}}^{{K_{i}}}} \right|}}}} \right\} \le r} \right) \nonumber \\
 &= \Pr \left( {F_{{{\left| {h_{{i}}^1} \right|}^2}} \le r, \ldots ,F_{{{\left| {h_{{i}}^{{K_{i}}}} \right|}^2}} \le r} \right) \nonumber\\
 &= {F_{{{\left| {h_{{i}}^1} \right|}^2},...,{{\left| {h_{{i}}^{{K_{i}}}} \right|}^2}}}\left( {r,...,r} \right),
\end{align}
 where (9) denotes the joint statistics for a set of ${K_i}$ interdependent variables ${\lvert {h_{{n}}^{{k_{n}}}} \rvert^2}$ corresponding to every port ${k_{n}} \in \left\{ {1, \ldots ,{K_{n}}} \right\}$. By leveraging Sklar’s theorem, we can characterize the joint statistics of $N_i$ interdependent random variables. This approach requires only the individual marginal distributions to synthesize the overall multivariate framework.
 Hence, 
 ${F_{{{\lvert {h_{{i}}^{{k_{i}}}}\rvert^2}}}}\left( r \right)$ can be given by
 \begin{equation}
 \begin{aligned}
{F_{g_{i}}\left( r \right)} = {\Phi _{{{\bf{R}}}}}\left( {{\phi ^{ - 1}}\left( {{F_{{{\left| {h_{{i}}^1} \right|}^2}}}\left( r \right)} \right)}, \ldots ,{\phi ^{ - 1}}\left( {{F_{{{\left| {h_{{i}}^{{K_{i}}}} \right|}^2}}}\left( r \right)} \right) \right),
\end{aligned}
 \end{equation}
where ${\phi ^{ - 1}}\left( {{F_{{{\lvert {h_{{i}}^{{k_{i}}}} \rvert}^2}}}\left( r \right)} \right) = \sqrt 2 {\rm{er}}{{\rm{f}}^{ - 1}}\left( {2{F_{{{\lvert {h_{{i}}^{{k_{i}}}} \rvert}^2}}}\left( r \right) - 1} \right)$ indicates the quantile function of the standard normal distribution. The symbol $\Phi_{\mathbf{R}}$ represents the joint CDF of a zero-mean multivariate normal distribution, characterized by the correlation matrix $\mathbf{R}$. Here, the correlation matrix $\mathbf{R}$ is determined by the physical port separation and the isotropic-scattering correlation model, rather than being introduced independently; it is then used by the Gaussian Copula to construct the joint distribution of correlated port gains while preserving the marginal fading distribution of each port.
 Finnaly, ${F_{g_{i}}\left( r \right)}$ can be given by
\begin{equation}
\begin{aligned}
 {F_{g_{i}}\left( r \right)}=\Phi_{\mathbf{R}}\left(\phi^{-1}\left(\frac{\gamma\left(m,\frac{m r\left(1+d_{i}^{\alpha}\right)}{\omega_{0}}\right)}{\Gamma\left(m\right)}\right),\right. \\  \left.
 \ldots,\phi^{-1}\left(\frac{\gamma\left(m,\frac{m r\left(1+d_{i}^{\alpha}\right)}{\omega_{0}}\right)}{\Gamma\left(m\right)}\right)\right).
\end{aligned}
\end{equation}
\section{OUTAGE PROBABILITY}\label{MAXIMIZE TOTAL RATE STRATEGY}

This section focuses on deriving the outage probabilities for users $n$ and $f$ within the FAS-NOMA networks. To reveal the underlying system behavior, we further provide asymptotic outage characterizations and quantify the achievable diversity orders at high SNRs. Additionally, the system throughput is evaluated under delay-constrained scenarios to offer a thorough performance assessment.

\subsection{Outage Probability of User n}
According to the NOMA scheme, a non-outage event occurs at user $n$ if and only if the following two conditions are simultaneously satisfied: 1) User $n$ can correctly decode the signal intended for user $f$. 2) User $n$ can successfully detect its own signal after removing the interference from user $f$. Based on these explanation,
the outage probability of user n for FAS-NOMA networks can be defined as
\begin{align}
P_{n}=\left[\begin{array}{c}1-\mathrm{P}_\mathrm{r}\left(\gamma_{f\rightarrow n}>\gamma_{th_f},\gamma_{ n}>\gamma_{th_n}\right)\end{array}\right],
\end{align}
 where ${\gamma _{t{h_f}}} = {2^{{R_f}}} - 1$ and  ${\gamma _{t{h_n}}} = {2^{{R_n}}} - 1$ denote the target SNRs for decoding $x_n$ and $x_f$. The corresponding target data
rate of user $n$ and $f$ are denoted as $R_n$ and $R_f$, respectively. The subsequent theorem establishes the outage probability formula for user $n$ within FAS-NOMA architectures.\\ 
 \textbf{Theorem 1.} \textit{The approximate formulation for outage probability of user ${n}$ for FAS-NOMA networks can be given by
 \begin{align}
P_{n}\approx &\frac{1}{2}\sum_{n=1}^{N}\beta_n\left[\Phi_{\mathbf{R}}\left(\phi^{-1}\left(1-e^{-\chi_{n}\varepsilon_M}\sum_{k=0}^{m-1}\frac{1}{k!}(\chi_{n}\varepsilon_M)^k\right),\right. \right.  \nonumber \\& \ldots, \left. \left. \phi^{-1}\left(1-e^{-\chi_{n}\varepsilon_M}\sum_{k=0}^{m-1}\frac{1}{k!}(\chi_{n}\varepsilon_M)^k\right)\right)\right],
 \end{align}
 where ${\varepsilon_{M}} =\max \{ \frac{{{\gamma _{thf}}}}{\rho \left( {{a_{f}} - {a_{n}}{\gamma _{th}}_f} \right)},\frac{{{\gamma _{t{h_n}}}}}{{{a_{n}}\rho }}\}$, where N is a parameter to ensure a complexity-accuracy tradeoff, ${w_j} = \frac{\pi }{N}$, ${{\theta _j} = {\rm{cos}}\left( {\frac{{2j - 1}}{{2N}}\pi } \right)}$, ${\chi_A} = \frac{{{\ell_{n,j}}m }}{{{\omega _0}}}$, $\ell_{n,j}=1+ {\left( {\frac{{{{\cal R}_A}}}{2}{\theta _j} + \frac{{{{\cal R}_A}}}{2}} \right)^\alpha }$, ${\beta _{n}} = {w_n}\sqrt {1 - {\theta _n}^2} \left( {{\theta _n} + 1} \right)$.\\
  \indent Proof: See Appendix A.}
 \subsection{Outage Probability of User f}
An outage for the distant user occurs whenever the terminal fails to reliably recover its intended message. Consequently, the outage likelihood for user $f$ is formulated as
 \begin{align}
 {P_{{f}}} = {{\rm{P}}_{\rm{r}}}\left( {\gamma _{f}} < {\gamma _{t{h_f}}} \right).
 \end{align}
 \textbf{Theorem 2.} \textit{The approximate formulation for outage probability of the user $f$ for FAS-NOMA networks is given by
 \begin{align}
P_{f}\approx&\frac{1}{\mathcal{R}_E}\sum_{n=1}^N\beta_f\left[\Phi_{\mathbf{R}}\left(\phi^{-1}\left(1-e^{-\chi_{f}\varepsilon}\sum_{k=0}^{m-1}\frac{1}{k!}\left(\chi_{f}\varepsilon\right)^k\right),
\right. \right. \nonumber \\& \left. \left. \ldots,\phi^{-1}\left(1-e^{-\chi_{f}\varepsilon}\sum_{k=0}^{m-1}\frac{1}{k!}(\chi_{f}\varepsilon)^k\right)\right)\right],
\end{align}
where $\varepsilon=\frac{\gamma_{thf}}{\rho\left(a_{f}-a_{n}\gamma_{thf}\right)}$}, ${\mathcal{R}_{E}}={\mathcal{R}_{B}} +{\mathcal{R}_{C}}$, ${\chi_f} = \frac{{{\ell_{f,j}}m }}{{{\omega _0}}}$, $s_j=\frac{{\mathcal{R}_{B}}-{\mathcal{R}_{C}}}{2}(\theta _j+1)+R_{C}$, $\ell_{f,j}=1+s_j^2$, ${\beta _{f}} = {w_j}\sqrt {1 - {\theta _j}^2}s_j $.
\indent \textit{Proof: See Appendix B.}
\subsection{Diversity Analysis} 
The diversity gain is a critical performance indicator that dictates the robustness of wireless networks against deleterious fading effects. Understanding this metric provides the theoretical framework required to optimize network configurations and design sophisticated interference-mitigation schemes. Formally, the diversity gain is expressed as
 \begin{align}
 D =  - \mathop {{\rm{lim}}}\limits_{\rho  \to \infty } \frac{{{\rm{log}}\left( {P\left( \rho  \right)} \right)}}{{{\rm{log}}\rho }},
 \end{align}
where $P\left( \rho  \right)$ denotes the asymptotic outage probability formulation of users in the high SNR region. Accordingly, the asymptotic outage probability expression of user $n$ for FAS-NOMA networks can be derived from (13), and is given by the following corollary.\\
\textbf{Corollary 1.} \textit{ The asymptotic outage probability formulation of user $n$ for FAS-NOMA networks can be written by
\begin{align}
P_{{n}}^\infty  = \frac{1}{2}\sum\limits_{n = 1}^N {{\beta _{{n}}}} \left( {{\Phi _{{{\bf{R}}}}}\left( {{\phi ^{ - 1}}\left( {\sigma _{{n}}^\infty } \right), \ldots ,{\phi ^{ - 1}}\left( {\sigma _{{n}}^\infty } \right)} \right)} \right),
\end{align}
where $\sigma _{{n}}^\infty  \approx \frac{1}{{m !}}{\left( {\frac{{{d_n}m {\varepsilon _{\max }}}}{{{\omega _0}}}} \right)^m }$.}\\
\indent \textit{Proof: See appendix C.}\\
\textbf{Remark 1.} \textit{Upon plugging (18) into (17), the diversity gain achieved for $n$ is $mK$, which is proportional to both the Nakagami-$m$ fading severity parameter $m$ and the number of fluid antenna ports $K$. This indicates that the FAS is able to achieve a full diversity order, effectively harvesting the spatial diversity provided by the $K$ preset positions within the fluid space.}\\
\textbf{Corollary 2.} \textit{ Similar to (18), the asymptotic outage probability formulation of user $f$ for FAS-NOMA networks can be written by}
\begin{align}
P_{{f}}^\infty  = \frac{1}{\mathcal{R}_{E}}\sum\limits_{n = 1}^N {{\beta _{{f}}}} \left( {{\Phi _{{{\bf{R}}}}}\left( {{\phi ^{ - 1}}\left( {\sigma _{{f}}^\infty } \right), \ldots ,{\phi ^{ - 1}}\left( {\sigma _{{f}}^\infty } \right)} \right)} \right).
\end{align}
\textbf{Remark 2.} \textit{Upon plugging (19) into (17), the diversity gain achieved for user $f$ is $mK$. This reveals a compelling property of FAS-NOMA networks: although the user $f$ is continuously impaired by the inter-user interference without the aid of SIC, its spatial diversity order remains completely unaffected. It is capable of harvesting the full diversity gain jointly determined by the channel fading severity $m$ and the number of fluid antenna ports $K$.}
\begin{figure*}[!t]
\normalsize
\setcounter{MYtempeqncnt}{\value{equation}}
\setcounter{equation}{21} 
\begin{align}
	{R_n^{erg} = \frac{1}{{{\rm{ln}}2}}\int_0^\infty  {\frac{{1 - \frac{1}{2}\sum\limits_{n = 1}^N {{\beta _{{n}}}} \left[ {{\Phi _{{{\bf{R}}}}}\left( {{\phi ^{ - 1}}\left( {1 - {e^{ - \frac{{{\chi _{{n}}}x}}{{{a_n}\rho }}}}\sum\limits_{k = 0}^{m  - 1} {\frac{1}{{k!}}} {{(\frac{{{\chi _{{n}}}x}}{{{a_n}\rho }})}^k}} \right), \ldots ,{\phi ^{ - 1}}\left( {1 - {e^{ - \frac{{{\chi _{{n}}}x}}{{{a_n}\rho }}}}\sum\limits_{k = 0}^{m  - 1} {\frac{1}{{k!}}} {{(\frac{{{\chi _{{n}}}x}}{{{a_n}\rho }})}^k}} \right)} \right)} \right]}}{{1 + x}}} dx}	.
\label{eq:myequation}
	\end{align}
\hrulefill
 \setcounter{equation}{24} 
\centering
	\vspace*{4pt}
	\begin{align}
		& R_f^{erg}  \approx\frac{{{a_f}}}{{2{a_n}\ln 2}}\sum\limits_{i = 1}^N {\frac{\pi }{N}\sqrt {1 - t_i^2} } \nonumber \\
		& \times \frac{1-\frac{1}{\mathcal{R}_E}\sum_{n=1}^{N}\beta_{{n}}\left[\Phi_{\mathbf{R}}\left(\phi^{-1}\left(1-e^{-\chi_{B}\xi(t_{i})}\sum_{k=0}^{m-1}\frac{1}{k!}(\chi_{B}\xi(t_{i}))^{k}\right),\ldots,\phi^{-1}\left(1-e^{-\chi_{B}\xi(t_{i})}\sum_{k=0}^{m-1}\frac{1}{k!}(\chi_{B}\xi(t_{i}))^{k}\right)\right)\right]}{1+\xi(t_{i})} .\label{eq:myequation}
	\end{align}
\hrulefill
\vspace*{4pt}
\end{figure*}
\subsection{Delay-Constrained Transmission}
For delay-constrained scenarios with a constant transmission rate, the system throughput is directly governed by the outage probability. Utilizing the previously derived outage expressions, the throughput for the FAS-NOMA network in this transmission mode is formulated as follows.
\setcounter{equation}{19} 
\begin{align}
R = \left( {\begin{array}{*{20}{c}}
{1 - {P_{{f}}}}
\end{array}} \right){R_f} + \left( {\begin{array}{*{20}{c}}
{1 - {P_{{n}}}}
\end{array}} \right){R_n}.
\end{align}
where $P_n$ and $P_f$ are obtained from (14) and (16), respectively.
\section{Ergodic Data Rate}
This section investigates the ergodic throughput for users $n$ and $f$ within FAS-NOMA frameworks.
The receiver employs FAS that dynamically switches among multiple spatial positions to exploit channel fluctuations and enhance the spatial diversity gain. It is assumed that user $n$ can successfully detect and remove the information signal $x_{f}$ of user $f$ by applying the successive interference cancellation technique combined with position selection. Under the aforementioned assumption, the ergodic rate of user $n$ represents the probabilistic mean of the instantaneous rate under dynamic channel conditions, as derived below.

\begin{align}
{R_n^{erg}=\mathbb{E}\left[\log\left(1+\underbrace{\frac{{{\left| {h_{{n}}^{k_{{n}}^*}} \right|}^2}{a_{{n}}}\rho }{1 + d_{{n}}^\alpha}}_{X_1}\right)\right]}.
\end{align}
\indent Given the $K$-dimensional Gaussian Copula's intricacy, an explicit analytical result remains mathematically elusive. Thus, in the subsequent sections, MATLAB simulation software is employed to obtain the corresponding numerical results for validation and comparison.\\
\textbf{Theorem 4.} \textit{The approximate formulation for ergodic rate of user n for FAS-NOMA networks is given by (22), shown at the top of the next page.\\
 \indent Proof: The ergodic data rate of user n can be calculated as }

\textit{Utilizing (14), the CDF of $X_1$ is closely approximated by}
\setcounter{equation}{22} 

\begin{align}
&F_{X_{1}}\left(x\right)=\frac{1}{2}\sum_{n=1}^{N}\beta_{n}\left[\Phi_{\mathbf{R}}
\left(\phi^{-1}\left(1-e^{-\frac{\chi_{{n}}x}{a_n \rho}}\sum_{k=0}^{m-1}\frac{1}{k!}\right. \right. \right. \\ \nonumber&
 \left. \left. \left.\times (\frac{\chi_{{n}}x}{a_{n}\rho})^{k}\right), \ldots,
\phi^{-1}\left(1-e^{-\frac{\chi_{{n}}x}{a_n \rho}}\sum_{k=0}^{m-1}\frac{1}{k!} \times
(\frac{\chi_{{n}}x}{a_{n}\rho})^{k}\right)\right)\right].
\end{align}

\textit{Upon plugging (23) into (21), we can obtain (22). This concludes the proof.}

\textbf{Theorem 5. }\textit{Under Nakagami-$m$ fading channels, the approximate expression for ergodic data rate of user $f$ for FAS-NOMA networks can be approximated as (25), shown at the top of the next page, where $\xi(t_i)=\frac{L}{2}(t_i+1)$ and ${t_i} = \cos \left( {\frac{{2i - 1}}{{2N}}\pi }\right).$\\
\indent Proof: See Appendix D.}
\subsection{Slope Analysis}
Analogous to the diversity gain, the high-SNR slope quantifies the ergodic capacity expansion relative to SNR, expressed as
\setcounter{equation}{25} 
\begin{align}
S = \mathop {\lim }\limits_{\rho  \to \infty } \frac{{R_{erg}^\infty \left( \rho  \right)}}{{\log \left( \rho  \right)}},
\end{align}
where $R_{erg}^\infty \left( \rho \right)$ denotes the estimated average rate for high-SNR regimes. \\
\textbf{Corollary 3. }\textit{The approximate formulation for the ergodic data rate of user $n$ in the FAS-NOMA networks can given by 
\begin{align}
&R_{{n,erg}}^\infty (\rho )\approx {\log _2}\rho  + {\log _2}{a_n} + \frac{1}{{\ln 2}}\left\{ \sum\limits_{j = 1}^{{M_ + }} {w_j^{(\Lambda )}} \right. \\ \nonumber
&\left. \times \left[ {e^{{t_j}}}(1 - {F_{X_n}}({e^{{t_j}}})) \right] - \sum\limits_{j = 1}^{{M_ - }} {w_j^{(\Lambda )}} \left[ {e^{{v_j}}}{F_{X_n}}({e^{ - {v_j}}}) \right] \right\},
\end{align}
where $w_j^{(\Lambda )} = \frac{{{x_j}}}{{{{\left[ {(M + 1){L_{M + 1}}({x_j})} \right]}^2}}}$, $M_+$ and $M_-$ are  used to approximate the two integrals in (27), corresponding to the positive and negative exponential terms, respectively.\\
\indent Proof: See Appendix E.}\\
\textbf{Remark 3.} \textit{By plugging (27) into (26), it can be observed that the high-SNR rate-scaling coefficient for user $n$ equals one, echoing former findings on FAS-NOMA networks. This observation reveals that while the FAS port-selection mechanism effectively amplifies the instantaneous channel gain, it fundamentally does not alter the logarithmic scaling behavior of the capacity with respect to the transmit SNR.}\\
\textbf{Corollary 4. }\textit{Based on (25), when $\rho $  tends to infinity, the asymptotic ergodic rate of user $f$ for FAS-NOMA networks can be given by}
\begin{align}
R_{f,erg}^\infty  = \log \left[ {1 + \left( {\frac{{{a_{f}}}}{{{a_{n}}}}} \right)} \right],
\end{align}
\textbf{Remark 4.} \textit{By plugging (28) into (26), it is evident that the high-SNR slope for the far user $f$ drops to zero in FAS-NOMA networks. This reveals that although employing FAS significantly boosts the effective channel strength in the low-to-medium SNR regimes, it fails to alter the fundamental power-scaling law, as the far user remains strictly interference-limited at high SNRs.}
\subsection{Latency-tolerant Transmission}
For latency-tolerant transmission scenarios, the information transmission rate at the BS is strictly governed by the ergodic channel capacity of the users. The latency-tolerant sending mode assumes that both users experience quasi-static fading during each transmission block, and the base station can adapt its transmission strategy based on the statistical channel information rather than instantaneous channel realizations. Accordingly, the FAS-NOMA networks throughput across Nakagami-$m$ fading scenarios evaluates to
\begin{align}
{R_{dt}} = R_f^{erg} + R_n^{erg},
\end{align}
where $R_n^{erg}$ and $R_f^{erg}$  can be obtained from (27) and (28), respectively.
\begin{table}[t]
\caption{The Parameters for Simulation Results}
\label{table_sim}
\centering
\setlength{\tabcolsep}{3pt}
\begin{tabular}{|p{45pt}|p{125pt}|p{55pt}|}
\hline
Symbol & Quantity & Value \\
\hline
$a_{n}, a_{f}$ & Power allocation factors & 0.2, 0.8 \\
\hline
$R_{n}, R_{f}$ & Targeted data rates & 1 BPCU \\
\hline
$\mathcal{R}_{A}$ & Radius of the circular distribution region for user group A & 2 m \\
\hline
$\mathcal{R}_B, \mathcal{R}_C$ & Inner and outer radii of the annular region for user group B & 8 m, 10 m \\
\hline
$\alpha$ & Path-loss exponent & 2 \\
\hline
\end{tabular}
\end{table}
\section{NUMERICAL RESULTS}

This section provides computer-based results to substantiate our mathematical analysis and investigate system efficacy considering random spatial user locations. The goal here is to confirm the validity of our derived expressions and illustrate the superiority of FAS-enhanced NOMA over traditional benchmarks. The roles of adjustable factors $K$ (total ports) and $W$ (fluid antenna size) in shaping FAS-NOMA performance are explored under Nakagami-$m$ fading ($m=2$), assuming a unit scale parameter $\omega_0=1$ for power normalization. In the numerical examples, both users are assumed to employ the same FAS configuration; therefore, $K$ and $W$ are used as compact notations for the common total port number and the common two-dimensional FAS aperture size, respectively. The default setting $m=2$ represents a moderate-fading scenario; as $m$ decreases toward $1$, i.e., Rayleigh fading, the channel fading becomes more severe and the outage probability increases. Nevertheless, the FAS port-selection mechanism can still maintain a reliability gain over TAS-NOMA under different fading severities. For notational simplicity, Table I summarizes the simulation parameters used in this paper, where BPCU is short for bits per channel use. To ensure high-fidelity Gaussian-quadrature-based estimations, the complexity-vs-precision balancing factors are assigned as $N = 300$ and  $M_+= M_{-} = 100$.
 Additional convergence checks confirm that the adopted quadrature orders lead to stable outage results, and further increasing the quadrature order only produces negligible numerical variations.
 These values have been extensively validated in recent stochastic geometry and performance evaluations to provide sufficient convergence precision for complex channel statistics \cite{Zhang2022TCOM}. For comprehensive performance comparison, the TAS-NOMA benchmark is configured as a conventional fixed single-antenna receiver without any port-selection capability. The same user distribution, path-loss model, fading parameters, power allocation coefficients, target rates, and noise power are adopted for TAS-NOMA and FAS-NOMA. To insure a fair assessment of the NOMA gain over the weaker link, the FAS-OMA baseline is specifically evaluated based on the user $f$'s performance. These baseline settings align with standard performance evaluation methodologies in recent NOMA literature \cite{Liu2022NGMA}.\\
\begin{figure}[!t]
    \centering
    \includegraphics[width=3.2in]{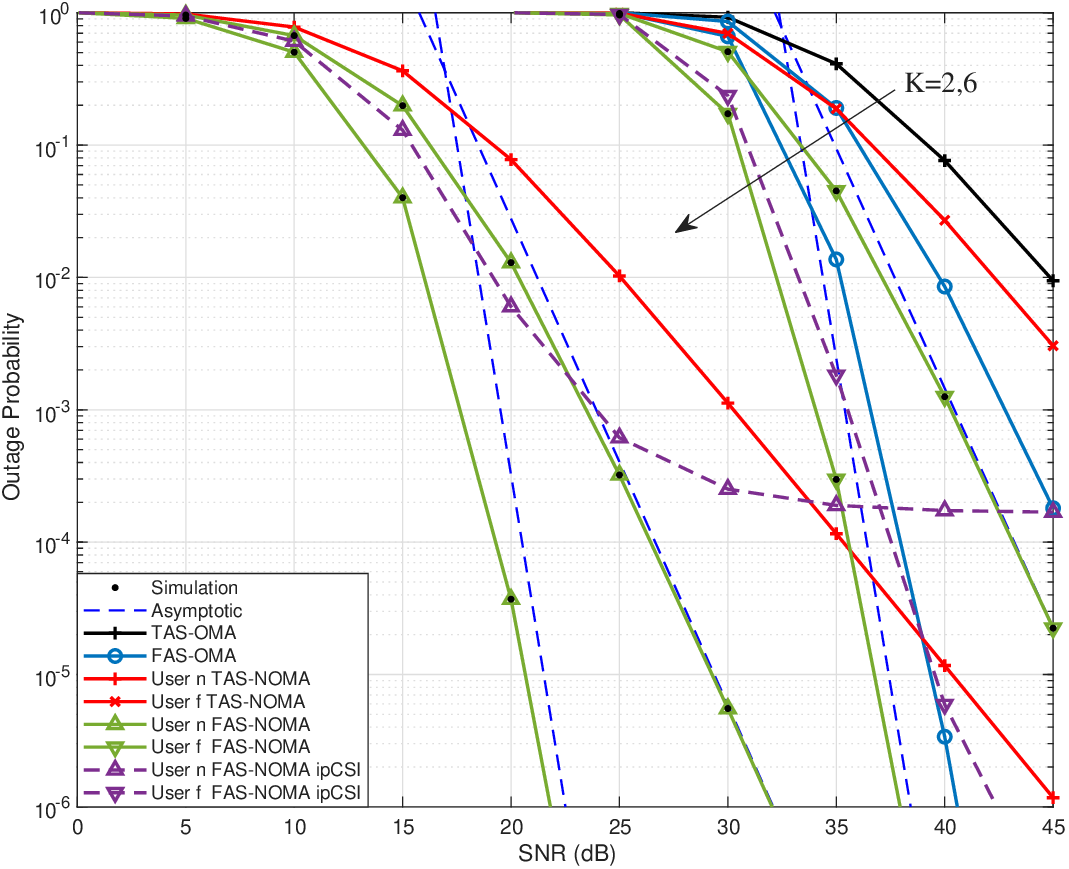}
    \caption{Outage probability versus SNR with $W=2\lambda^2$.}
    \label{fig:op_snr_W2}
\end{figure}

\indent Fig. 2 plots the outage probability performance for two users in FAS-NOMA networks as a function of the SNR under a fixed normalized FAS size $W=2\lambda^2$. The approximate theoretical curves for the outage probability of two users for FAS-NOMA are plotted according to (14), (16) and (18), (19), respectively. Markers, solid lines, blue dashed lines, and purple dashed lines represent Monte Carlo simulations, exact analytical results, high-SNR asymptotic expressions, and ipCSI results, respectively. As illustrated, an excellent agreement is observed among the derived analytical expressions, the asymptotic approximations, and the Monte Carlo simulation results over the evaluated SNR range, which validates the accuracy of the analysis and the adopted FAS channel assumptions. Moreover, the additional ipCSI curves with $\delta=0.08$ are located above their perfect-CSI counterparts, indicating that channel estimation errors degrade the outage performance of both users and may cause a high-SNR saturation tendency.
\begin{figure}[t!]
    \begin{center}
        \includegraphics[width=3.2
        in]{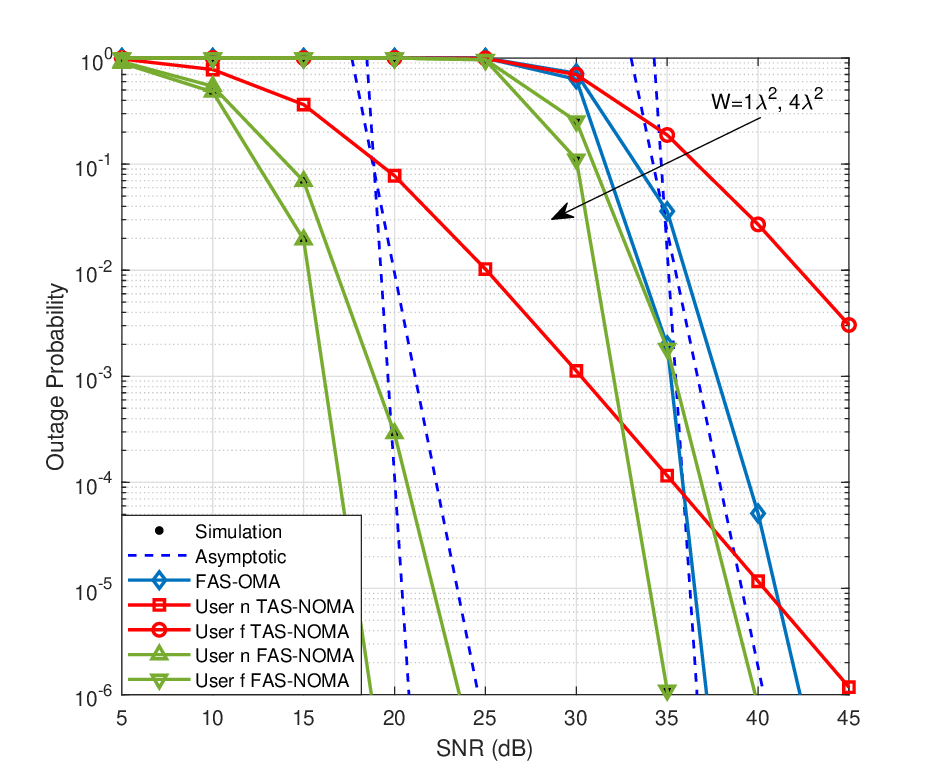}%
        \caption{Outage probability versus SNR with $K=6$}
        \label{NOMA-OMA}
    \end{center}
\end{figure}
\begin{figure}[t!]
    \begin{center}
        \includegraphics[width=3.2
        in]{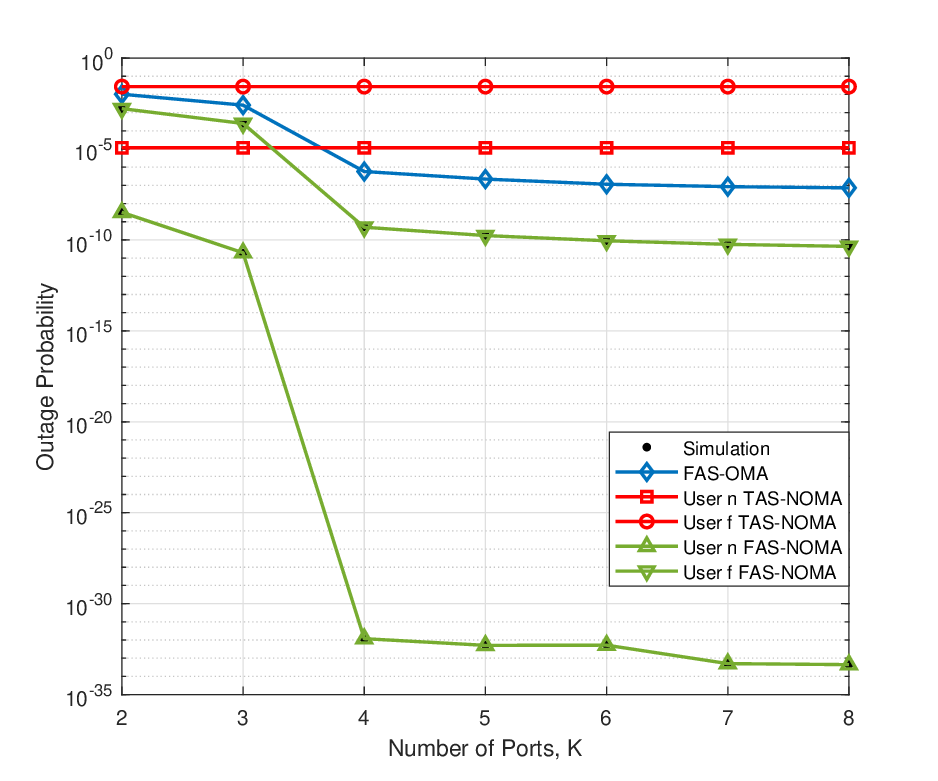}%
        \caption{Outage probability versus K when $W=2\lambda^2$ and SNR = $40 dB$}
        \label{NOMA-OMA}
    \end{center}
\end{figure}
 We first focus on the fixed-antenna benchmarks. The results show that, under the considered power allocation and rate targets, both near and far TAS-NOMA users achieve lower outage probabilities than the TAS-OMA scheme. This is because, in NOMA, both users are allowed to occupy the entire time-frequency resource, which leads to a higher effective received SNR compared with OMA. In addition, the near TAS-NOMA user further benefits from SIC and therefore attains the best reliability among all TAS-based schemes. 
 Regarding the FAS-based schemes, it is evident that FAS-OMA and FAS-NOMA provide considerably lower outage probabilities than their TAS counterparts over the whole SNR region. Even with a single RF chain and only one active port at each time, exploiting a small number of fluid-antenna ports brings a remarkable spatial-diversity gain by allowing each user to select the port with the strongest instantaneous channel and thereby avoid deep fades. Increasing the port number from $K = 2$ to $K = 6$ consistently lowers the outage probability for both OMA and NOMA, with the most pronounced improvements observed at moderate and high SNRs. The reason is that, for a fixed FAS length, a larger port count provides a finer spatial sampling of the channel; although the ports become more correlated, the additional selectable links still translate into an effective diversity and SNR gain. Among all schemes, the user $n$ with $K = 6$ achieves the smallest outage probability thanks to the combined effect of port-selection diversity and interference cancellation. Additionally, the distant FAS-NOMA receiver demonstrates a substantial gain relative to the far TAS-NOMA counterpart. This demonstrates that the port-selection diversity is highly effective even for the user experiencing poorer channel conditions and non-orthogonal interference. The substantial outage improvements achieved by dynamically selecting ports within a limited area highlight the superiority of FAS over legacy single-antenna configurations, a conclusion that perfectly echoes previously published fluid antenna analyses. \\
\indent Fig. 3 plots the outage probability versus the SNR for a fixed number of ports $K = 6$, where the normalized fluid-antenna size is set to $W = 1\lambda^2$ and $W=4\lambda^2$. As can be observed that at high SNRs, the asymptotic curves perfectly match the exact and simulated results, validating our theoretical analysis. For all FAS-based schemes, enlarging the aperture from $W=1\lambda^2$ to $W=4\lambda^2$ significantly reduces the outage probability. This confirms that expanding the movable range weakens the spatial correlation among densely packed ports, enabling the dynamic port-selection mechanism to find a superior channel realization and avoid deep fades. Similar to Fig. 2, the FAS-aided schemes strictly outperform their TAS-NOMA benchmarks across the entire SNR range. Benefiting from both spatial diversity and successful SIC, the near FAS-NOMA user consistently achieves the lowest outage probability. Meanwhile, although the far FAS-NOMA user experiences higher outages than the near user, it still exhibits a considerable reliability improvement over the conventional TAS-NOMA far user.\\
\indent Fig. 4 plots the outage probability versus the number of ports, $K$, for a fixed normalized FAS size $W=2\lambda^2$ at a transmit SNR of 40 dB. As expected, the TAS-NOMA baselines remain flat since fixed antennas cannot exploit additional spatial ports, with the user $n$ naturally outperforming the user $f$ due to better channel conditions and SIC. In contrast, all FAS-based schemes improve significantly as $K$ increases. Specifically, enlarging $K$ from 2 to 4 drastically reduces the outage probability for both FAS-OMA and FAS-NOMA. However, further increasing $K$ yields only marginal gains. This diminishing return occurs because densely packing ports within a fixed aperture increases spatial correlation, fundamentally limiting additional spatial diversity. The near FAS-NOMA user benefits most, with its outage probability plummeting by over twenty orders of magnitude before stabilizing at an extremely low floor. Meanwhile, the far FAS-NOMA user consistently outperforms its TAS-NOMA counterpart across all $K$. Such findings indicate that utilizing a modest quantity of fluid antenna ports can effectively harvest the majority of spatial diversity gains, a phenomenon that perfectly corroborates existing correlated fading theories.In practice, increasing $K$ also introduces additional channel-sounding overhead, port-switching latency, and energy consumption. Therefore, the number of ports should be properly selected by balancing the diversity gain and hardware implementation cost.\\
\begin{figure}[t!]
    \begin{center}
        \includegraphics[width=3.2
        in]{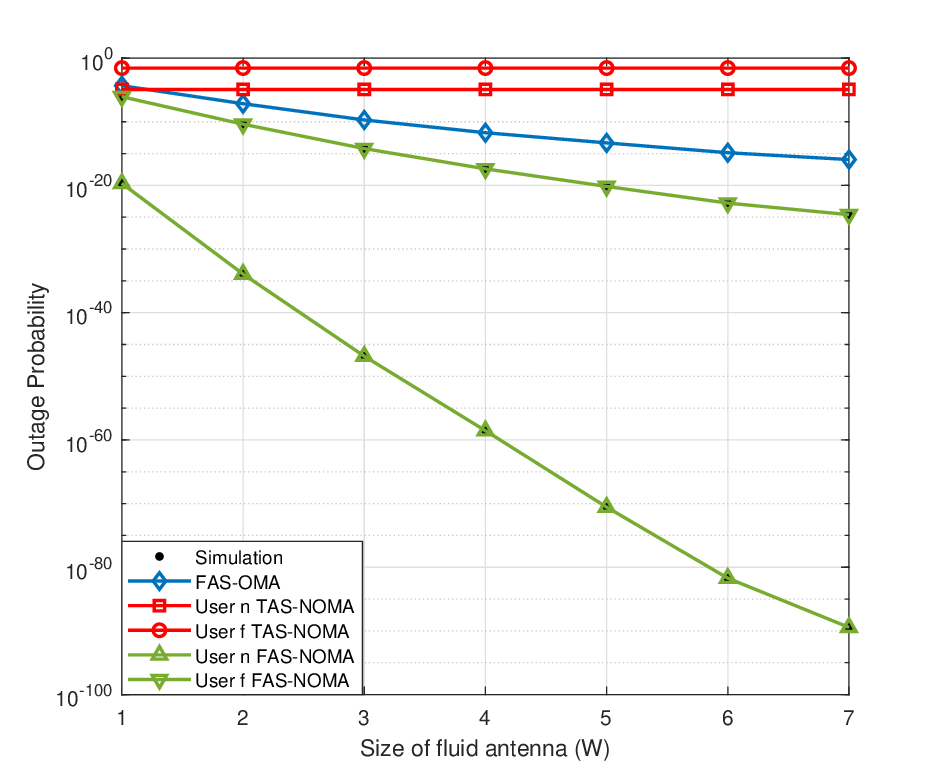}%
        \caption{Outage probability versus $W$ when $K=9$ and SNR = $40 dB$}
        \label{NOMA-OMA}
    \end{center}
\end{figure}
\indent Fig. 5 plots the outage probability versus the normalized fluid antenna size $W$ for a fixed number of ports $K=9$ at a high transmit SNR of $40$ dB. As expected, the TAS-NOMA baselines remain completely flat, since fixed antennas are unable to take advantage of the expanded spatial dimensions.In contrast, the outage probabilities for all FAS-based schemes drop steadily as $W$ increases. Notably, the near FAS-NOMA user attains the best outage performance, succeeded by the far user and the FAS-OMA baseline. This trend confirms that for a densely packed FAS, enlarging the aperture $W$ effectively weakens the spatial correlation among the ports. Consequently, this enhances the spatial diversity that FAS schemes can exploit to find a superior channel realization and avoid deep fades. However, in practical mobile terminals, the increase of $W$ is constrained by the available aperture, antenna packaging, and switching/control circuit, and thus should be balanced with the hardware implementation cost.\\
\begin{figure}[t!]
    \begin{center}
        \includegraphics[width=3.2
        in]{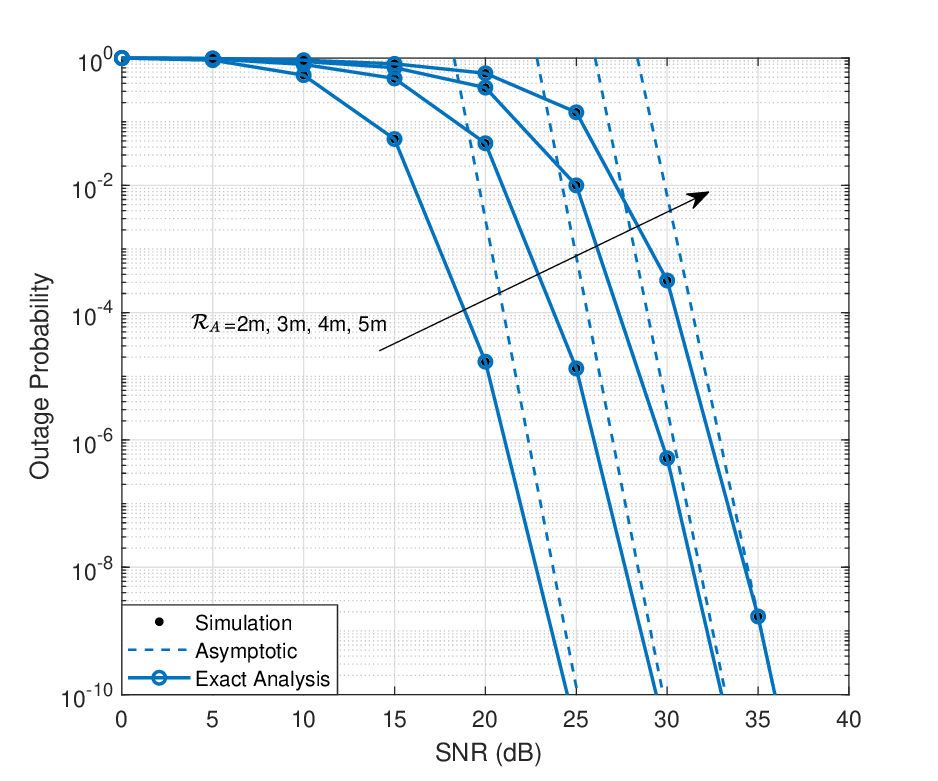}%
        \caption{Outage probability of the near users versus SNR with different $\mathcal{R}_A$, where $K=4, W=2\lambda^2$}
        \label{NOMA-OMA}
    \end{center}
\end{figure}
\indent Fig. 6 presents the outage probability of the user $n$ in the FAS-NOMA networks versus the SNR under different user distribution radii $\mathcal{R}_A$. According to our analytical derivations, the exact theoretical curves and the high-SNR asymptotic approximations are drawn, which match the Monte Carlo simulation results perfectly. Notably, expanding the distribution radius $\mathcal{R}_A$ from 2 m to 5 m causes a severe degradation in the outage performance of user $n$. This decline stems from the aggravated average large-scale path loss associated with a broader deployment area, which inevitably weakens the received signal power and heightens the outage probability. Furthermore, every asymptotic trace maintains an identical slope within the high-SNR region. Such behavior stems from the spatial diversity order being exclusively dictated by internal FAS characteristics and fading intensity, instead of the macro-scale geographic separation. Therefore, expanding the user distribution radius only introduces a horizontal performance shift without compromising the diversity gain slope.\\
\begin{figure}[t!]
    \begin{center}
        \includegraphics[width=3.2
        in]{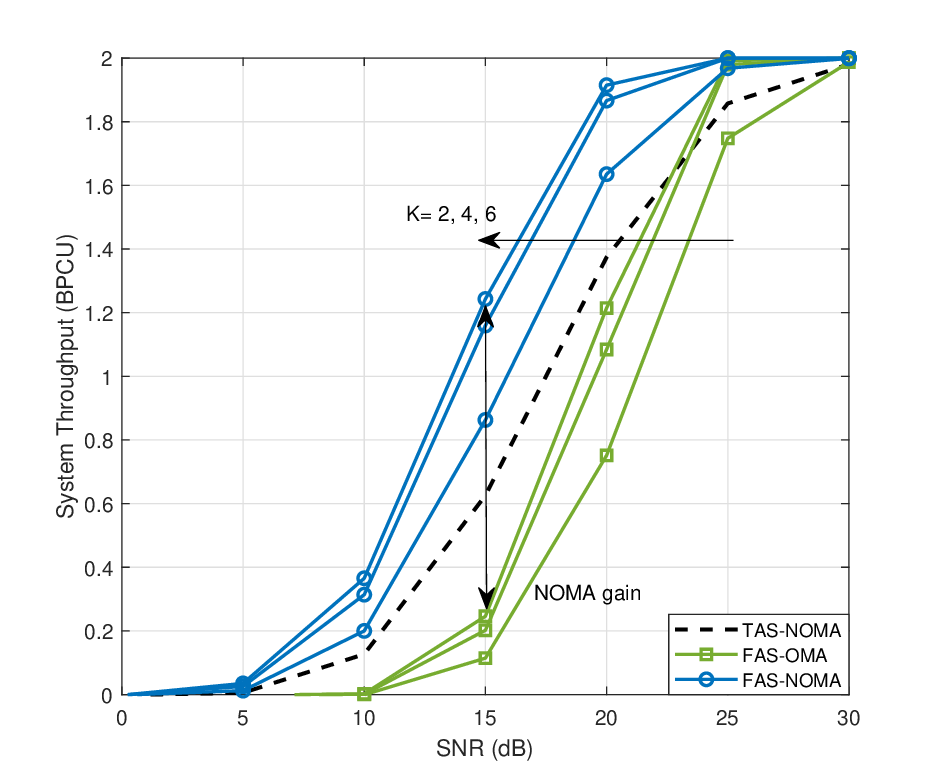}%
        \caption{System throughput in delay-constrained transmission mode versus SNR with $W = 2 \lambda^2$}
        \label{NOMA-OMA}
    \end{center}
\end{figure}
\indent Fig. 7 plots the system throughput in the delay-constrained transmission mode versus the SNR for different numbers of ports $K$ under FAS-OMA and FAS-NOMA. At low SNRs, the throughput is nearly zero, but it steadily increases and eventually saturates at a ceiling of 2 BPCU when outages become negligible. For a given SNR, FAS-NOMA consistently achieves a higher throughput than FAS-OMA. The vertical gap marked as NOMA gain around 15 dB perfectly highlights this inherent throughput advantage of FAS-NOMA over its OMA counterpart.Furthermore, for both FAS-based schemes, increasing $K$ from 2 to 4 yields a substantial throughput gain in the medium-SNR region. However, further increasing $K$ from 4 to 6 provides a noticeably smaller improvement, exhibiting a diminishing marginal return. This behavior stems from two factors: first, as ports become densely packed within a fixed FAS aperture, the heightened spatial correlation fundamentally limits the extra spatial diversity; second, since the delay-constrained throughput is bounded by the target rates, once the outage probabilities are already pushed close to zero by $K=4$, any further reduction in outages contributes marginally to the overall throughput. This gain comes from the joint effect of FAS port-selection diversity and NOMA resource sharing: FAS reduces the outage probability by improving the selected channel condition, while NOMA avoids the strict resource partitioning of OMA in the medium-SNR region.\\
\begin{figure}[t!]
    \begin{center}
        \includegraphics[width=3.2
        in]{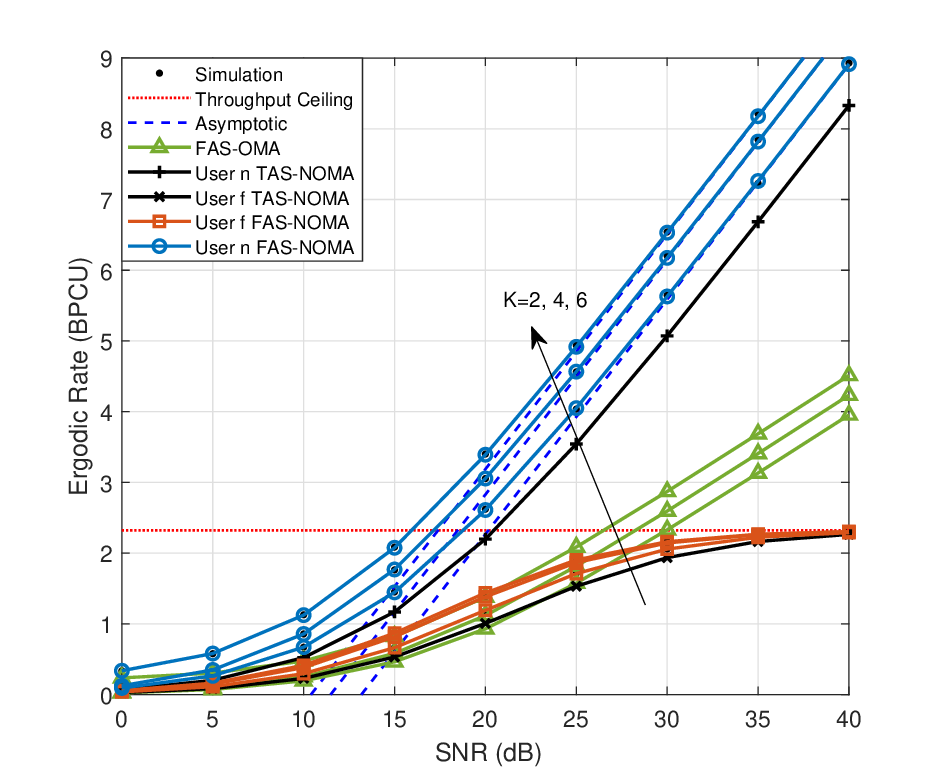}%
        \caption{Ergodic data rate versus SNR with $W=2 \lambda^2$}
        \label{NOMA-OMA}
    \end{center}
\end{figure}
\begin{figure}[t!]
    \begin{center}
        \includegraphics[width=3.2
        in]{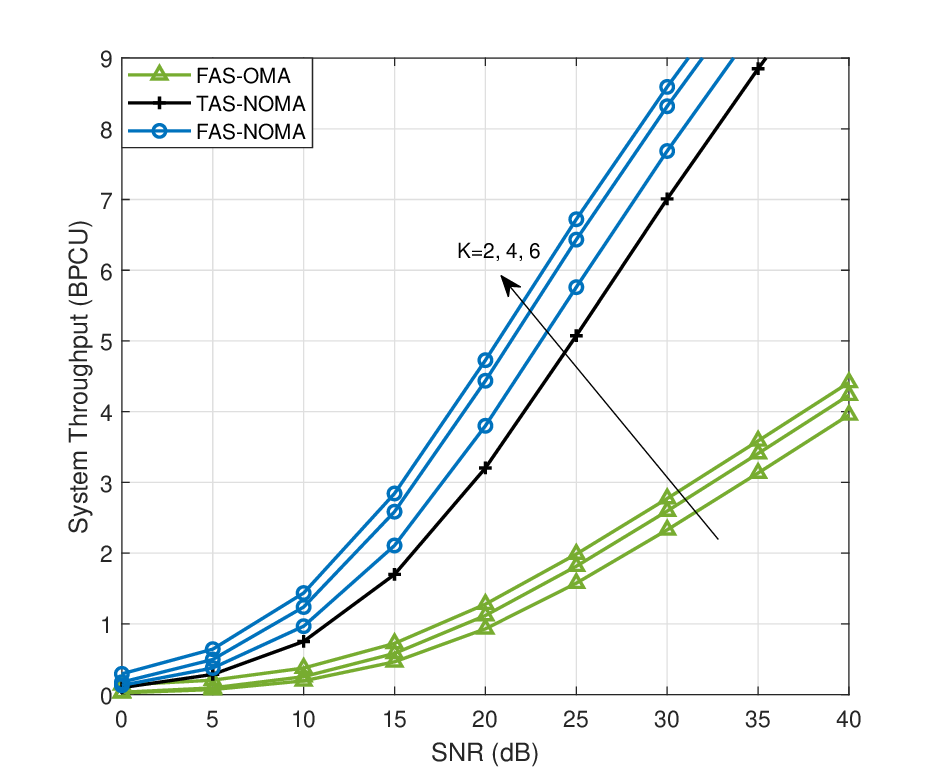}%
        \caption{System throughput in latency-tolerant transmission mode versus SNR with $W=2 \lambda^2$}
        \label{NOMA-OMA}
    \end{center}
\end{figure}
\indent Fig. 8 illustrates the ergodic data rates of user $n$ and user $f$ under various access schemes versus the average transmit SNR, with the number of FAS ports set to $K = 2, 4, 6$. First, it can be observed that user $n$ in FAS-NOMA achieves the highest ergodic data rate and grows logarithmically without bound. This is because user $n$ can perfectly cancel the interference from user $f$ via SIC, thereby enjoying the full resource utilization advantage of NOMA. In contrast, the ergodic data rate of the far user $f$ in FAS-NOMA increases rapidly at low SNRs but becomes saturated at a rate ceiling in the high-SNR regime. This phenomenon occurs because user $f$ treats user $n$'s signal as interference, rendering user $f$ interference-limited at high SNRs regardless of the transmit power. In the high-SNR regime, the desired signal and the intra-NOMA interference of user $f$ are both amplified by the same selected FAS channel gain, so the port-selection gain is largely cancelled in the SINR ratio. Therefore, FAS can accelerate the convergence to the rate ceiling, but the ceiling itself is mainly determined by the NOMA power allocation coefficients. An interesting crossing phenomenon can be observed between FAS-OMA and user $f$ in FAS-NOMA. At low and medium SNRs, user $f$ in FAS-NOMA outperforms FAS-OMA since NOMA allows the user to utilize the entire frequency resource, whereas OMA suffers from a strict half-resource penalty. However, as the SNR increases, the FAS-OMA curves, which are free from inter-user interference, continue to increase with SNR and eventually surpass the saturated far-user FAS-NOMA curves. Furthermore, compared with the TAS-NOMA baselines, the FAS-aided schemes provide substantially larger ergodic rates. The transition from $K=2$ to $K=6$ ports delivers substantial spatial diversity benefits, thereby accelerating the far user's convergence toward its rate ceiling. Nevertheless, the performance gap between $K=4$ and $K=6$ is smaller than that between $K=2$ and $K=4$, which indicates a diminishing marginal return due to the heightened spatial correlation among densely packed ports over a fixed FAS length.\\
\indent Fig. 9 plots the system throughput versus SNR for FAS-NOMA networks in the latency-tolerant transmission mode, with $W=2 \lambda^2$ and different numbers of FAS ports $K=2, 4, 6$. Evidently, the developed FAS-NOMA strategy exhibits uniform superiority against the FAS-OMA baseline throughout the evaluated SNR regime. Furthermore, expanding the FAS port count elevates the total throughput across both methods, with FAS-NOMA demonstrating superior scaling, particularly within mid-to-high SNR regimes.
\section{Conclusion}
In this article, we have studied the stochastic geometry-based FAS-NOMA networks over Nakagami-$m$ fading channels, which can exploit dynamic port selection to significantly enhance link reliability. Specifically, we have obtained analytical and asymptotic expressions for the outage probability, the ergodic data rate of FAS-NOMA networks. The system  of FAS-NOMA networks was surveyed in both delay-constrained and latency-tolerant transmission modes. Numerical experiments have presented to verify that FAS-NOMA has ability to provide the enhanced performance compared to TAS-NOMA, TAS-OMA, and FAS-OMA schemes.

\section*{Appendix~A: Proof of Theorem 1} \label{Appendix:A}
\renewcommand{\theequation}{A.\arabic{equation}}
\setcounter{equation}{0}
Define $X_n=\frac{\lvert h_n^{k_n^*}\rvert^2}{1+d_n^\alpha}$. Substituting (7) and (8) into (13), the outage probability of the user $n$ is given by
 \begin{align}
 {P_n=\begin{bmatrix}1-\mathrm{P_r}\left(X_n>\frac{{{\gamma _{thf}}}}{\rho \left( {{a_{f}} - {a_{n}}{\gamma _{th}}_f} \right)},X_n>\frac{\gamma_{th_n}}{a_{n}\rho}\right)\end{bmatrix}}.
 \end{align}
 The CDF of $X_n$ is given by
 \begin{align}
{F_{{{X_n}}}}\left( y \right) =& \frac{2}{{{ \mathcal{R}}_A^2}}\int_0^{{{\cal R}_A}} {\Phi _{{{\bf{R}}}}}\left( {{\phi ^{ - 1}}\left(  {\frac{{\gamma \left( {m ,\frac{{m y\left( {1 + {z^\alpha }} \right)}}{{{\omega _0}}}} \right)}}{{\Gamma \left( m \right)}}} \right)} \right.,\nonumber\\ 
 &\left.\ldots ,{\phi ^{ - 1}}\left(  {\frac{{\gamma \left( {m ,\frac{{m y\left( {1 + {z^\alpha }} \right)}}{{{\omega _0}}}} \right)}}{{\Gamma \left( m \right)}}} \right)\right)zdz.
\end{align}
Based on (A.2), the substitution of $z = \frac{{{{ R}_A}}}{2}\left( {x + 1} \right)$  into the equation yields , the CDF of the channel gain for the user $n$ can be derived by 
\begin{align}
{F_{X_n}}(y) =&  \frac{1}{2} \int_{-1}^1 \Bigl[ \Phi_{\mathbf{R}} \Bigl( \phi^{-1} \bigl( J_1(y) \bigr), \dots, \phi^{-1} \bigl( J_1(y) \bigr) \Bigr) \Bigr]\\ \nonumber &\times (x+1)dx,
\end{align}
where $J_1(y) = \frac{\gamma \left( m, m y(1 + (\frac{R_A}{2}(x+1))^\alpha) / \omega_0 \right)}{\Gamma(m)}$.

Furthermore, by applying the Gaussian-Chebyshev quadrature, (A.3) can be calculated as
\begin{align}
{F_{X_n}}\left( y \right) =&\frac{1}{2}\sum\limits_{n = 1}^N {{w_n}\sqrt {1 - {\theta _n}^2} } \left[ {\Phi _{\bf{R}}}\left( {\phi ^{ - 1}}\left( {J_1}(y)\right), \right. \right. \nonumber \\ &\left. \left. \ldots ,{\phi ^{ - 1}}\left( {J_1}(y) \right) \right) \right]\left( {{\theta _n} + 1} \right).
\end{align}
The CDF of equation $J_1(y)$ can be expressed in a cumulative summation form as
\begin{align}
J_2(y)=&1-e^{-\frac{\left[1+\left(\frac{R_A}{2}(\theta_n+1)\right)^\alpha\right]m y}{\omega_0}}  \nonumber \\ &\times \sum_{k=0}^{m-1}\frac{1}{k!}\left(\frac{\left[1+\left(\frac{R_A}{2}(\theta_n+1)\right)^\alpha\right]m y}{\omega_0}\right)^k.
\end{align}
Plugging (A.5) into (A.4), we can find the approximation of (A.3) as follows
\begin{align}
&{F_{X_n}}\left( y \right) \approx\frac{1}{2}\sum\limits_{n = 1}^N \beta _{n} \left[ \Phi _{\bf{R}}\left(\phi ^{ - 1}\left( 1 - {e^{ - \chi_A y}}\mathop \sum \limits_{k = 0}^{m  - 1} \frac{1}{{k!}}\right. \right.\right.
\nonumber \\  & \times \left. \left. \left.{{\left(\chi_{A} y \right)}^k}\right),\ldots,\phi ^{ - 1}\left( 1 - {e^{-\chi_A y}}\mathop \sum \limits_{k = 0}^{m - 1} \frac{1}{{k!}}{{\left( \chi_{A} y \right)}^k} \right)\right)\right].
\end{align}
Applying $\varepsilon_M \to y $ into (A.6), (14) is obtained, and the proof of the theorem is completed. The proof is completed.

\section*{Appendix~B: Proof of Theorem 2} \label{Appendix:B}
\renewcommand{\theequation}{B.\arabic{equation}}
\setcounter{equation}{0}
Define $Y_f=\frac{\lvert h_f^{k_f^*}\rvert^2}{1+d_f^\alpha}$ , and then substituting (4) into (13), the outage probability for user $f$ is formulated as
\begin{align}
 {P_{{B_f}}} = {{\rm{P}}_{\rm{r}}}\left( Y_f < \varepsilon \right).
\end{align}

The CDF for user $f$, which are uniformly distributed in an annular region with inner radius $\mathcal{R}_C$ and outer radius $\mathcal{R}_B$, is derived as follows
 \begin{align}
 F_{Y_f}\left(r\right)=&\frac{2}{\mathcal{R}_{F}^{2}}\int_{\mathcal{R}_{C}}^{\mathcal{R}_{B}}\left(\Phi_{\mathbf{R}}\left(\phi^{-1}\left(\frac{\gamma\left(m,\frac{m r\left(1+z^{\alpha}\right)}{\omega_{0}}\right)}{\Gamma\left(m\right)}\right),\right. \right. \nonumber\\ & \left. \left. ...,\phi^{-1}\left(\frac{\gamma\left(m,\frac{m r\left(1+z^{\alpha}\right)}{\omega_{0}}\right)}{\Gamma\left(m\right)}\right)\right)\right)zdz,
 \end{align}
 where ${\mathcal{R}_{F}}^{2}={\mathcal{R}_{B}}^{2}-{\mathcal{R}_{C}}^{2}$. The CDF of the channel gain for user $f$, obtained by approximating the above integral using Gaussian-Chebyshev quadrature similar to (14), can be given by
 \begin{align}
 &F_{Y_f}\left(r\right)\approx\frac{1}{\mathcal{R}_E}\sum_{n=1}^{N}\beta_{f}\left[\Phi_{\mathbf{R}}\left(\phi^{-1}\left(1-e^{-{\chi_f}r}\sum_{k=0}^{m-1}\frac{1}{k!}\right. \right. \right. \nonumber \\ & \times \left. \left. \left.  \left({\chi_f}r\right)^k\right),
 \ldots,\phi^{-1}\left(1-e^{-{\chi_f}r}\sum_{k=0}^{m-1}\frac{1}{k!}\left({\chi_f}r\right)^k\right)\right)\right],
 \end{align}
 where ${\mathcal{R}_{E}}={\mathcal{R}_{B}} +{\mathcal{R}_{C}}$, ${{\chi_f}} = \frac{{{d_{f}}m }}{{{\omega _0}}}$, $s_j=\frac{{\mathcal{R}_{B}}-{\mathcal{R}_{C}}}{2}(\theta _j+1)+R_{C}$, $d_{f}=1+s_j^2$, ${\beta _{f}} = {w_j}\sqrt {1 - {\theta^2 _j}}s_j $.
This concludes the proof.

\section*{Appendix~C: Proof of Corollary 1} \label{Appendix:B}
\renewcommand{\theequation}{C.\arabic{equation}}
\setcounter{equation}{0}
As $\varepsilon \to 0$, based on the series representation of the incomplete Gamma function, the approximate expression of the CDF is given by
\begin{align}
{F_{{{\left| h \right|}^2}}}\left( \varepsilon  \right) \approx \frac{1}{{m !}}{\left( {\frac{{{d_n}m \varepsilon }}{{{\omega _0}}}} \right)^m }.
\end{align}
 We define the symbolic term ${\sigma _{{n}}}$ within the user interruption probability equation for the purpose of simplifying our subsequent analysis.
 \begin{align}
 {\sigma _{{n}}} = 1 - {e^{ - {\chi _{{n}}}{\varepsilon _{MAX}}}}\mathop \sum \limits_{k = 0}^{m  - 1} \frac{1}{{k!}}{\left( {{\chi _{{n}}}{\varepsilon _{MAX}}} \right)^k}.
 \end{align}
According to (18), the high-SNR estimate of ${\sigma _{n}}$ evaluates to
 \begin{align}
 \sigma _{{n}}^\infty  \approx \frac{1}{{m !}}{\left( {\frac{{{d_n}m {\varepsilon _{\max }}}}{{{\omega _0}}}} \right)^m } \propto \frac{1}{{{\rho ^m }}}.
 \end{align}
The term ${\Phi _{{{\bf{R}}}}}\left( {{\phi ^{ - 1}}\left( {{\sigma _{{n}}}} \right), \ldots ,{\phi ^{ - 1}}\left( {{\sigma _{{n}}}} \right)} \right)$  represents a $K$-dimensional multivariate normal cumulative distribution function. As $\varepsilon $ to 0, its argument ${\phi ^{ - 1}}\left( {{\sigma _{{n}}}} \right)$ approaches  $-\infty$ its asymptotic behavior is typically proportional to ${\left( {{\sigma _{{A}}}} \right)^K}$. This is a well-established result in the tail probability analysis of multivariate distributions. Therefore, we can approximate this term as
\begin{align}
{\Phi _{{{\bf{R}}}}}\left( {{\phi ^{ - 1}}\left( {\sigma _{{n}}^\infty } \right), \ldots ,{\phi ^{ - 1}}\left( {\sigma _{{n}}^\infty } \right)} \right) \sim {G} \cdot {\left( {\sigma _{{n}}^\infty } \right)^K},
\end{align}
where ${G}$ is a constant dependent on the correlation matrix ${\bf{R}}$. 
\section*{Appendix~D: Proof of Theorem 5} \label{Appendix:B}
\renewcommand{\theequation}{D.\arabic{equation}}
\setcounter{equation}{0}
Based on (5), the ergodic data rate of user f for FAS-NOMA networks can be expressed as
\begin{align}
R_{{f}}^{erg,\infty}  &= \mathbb{E}\left[ {{\rm{log}}\left( {1 + {\gamma _{{f}}}} \right)} \right]\nonumber\\ 
 &= \mathbb{E}\left[ {\log \left( {1 + \underbrace {\frac{{{{\left| {h_{{f}}^{n_{{f}}^{\rm{*}}}} \right|}^2}{a_{{f}}}\rho }}{{{{\left| {h_{{f}}^{n_{{f}}^{\rm{*}}}} \right|}^2}{a_{{n}}}\rho  + 1 + d_{{f}}^\alpha }}}_{X_2}} \right)} \right]\nonumber\\
& = \frac{1}{{{\rm{ln}}2}}\mathop \int \nolimits_0^\infty  \frac{{1 - {F_{{X_2}}}\left( x \right)}}{{1 + x}}dx,
\end{align}
where $\mathbb{E}[\cdot]$ denotes the expectation operator. The CDF of $X_2$ is given by 
\begin{align}
&{F_{X_2}} = \frac{1}{R_D}\sum\limits_{n = 1}^N {{\beta _{{f}}}} \left[ {\Phi _{{{\bf{R}}}}}\left( {\phi ^{ - 1}}\left( 1 - {e^{ - {\chi _{{f}}}\varepsilon_{X_2} }}\mathop \sum \limits_{k = 0}^{m  - 1} \frac{1}{{k!}} \right.  \right. \right.\nonumber \\ & \times \left.\left.\left.{{\left( {{\chi _{{f}}}\varepsilon_{X_2} } \right)}^k} \right), \ldots ,{\phi ^{ - 1}}\left( 1 - {e^{ - {\chi _{{f}}}\varepsilon_{X_2} }}\mathop \sum \limits_{k = 0}^{m  - 1} \frac{1}{{k!}}  {{\left( {{\chi _{{f}}}\varepsilon_{X_2} } \right)}^k} \right) \right) \right],
\end{align}
where ${\varepsilon_{X_2} = \frac{x}{{\rho \left( {{a_{f}} - {a_{n}}x} \right)}}}$. 
Upon plugging (D.2) into (D.1), the asymptotic expression of ergodic data rate of user f can be approximated as
\begin{align}
R_{{f}}^\infty  =&\frac{1}{\mathrm{ln}2}\int_0^{\frac{a_{f}}{a_{n}}}\frac{1}{1+x}-\frac{1}{R_D}\sum\limits_{n = 1}^N {{\beta _{{f}}}} \nonumber \\& \times
\left[ {\Phi _{{{\bf{R}}}}}\left( {\phi ^{ - 1}}\left( 1 - {e^{ - {\chi _{{f}}}\varepsilon_{X_2} }}\mathop \sum \limits_{k = 0}^{m  - 1} \frac{1}{{k!}}{{\left( {{\chi _{{f}}}\varepsilon_{X_2} } \right)}^k} \right),\right. \right. \nonumber\\& \left. \left. \ldots ,{\phi ^{ - 1}}\left( 1 - {e^{ - {\chi _{{f}}}\varepsilon_{X_2} }}\mathop \sum \limits_{k = 0}^{m  - 1} \frac{1}{{k!}} {{\left( {{\chi _{{f}}}\varepsilon_{X_2} } \right)}^k} \right) \right) \right].
\end{align}
Utilizing the Gauss-Chebyshev integration technique within the prior expression yields (25), thus concluding the proof.

\section*{Appendix~E: Proof of Corollary 3} \label{Appendix:B}
\renewcommand{\theequation}{E.\arabic{equation}}
\setcounter{equation}{0}
The proof starts by providing the ergodic data rate of user n as follows:
\begin{align}
R_{n}^{erg}=\mathbb{E}\left[\log\left(1+\frac{{{{\left| {h_{{n}}^{k_{{n}}^*}} \right|}^2}{a_{{n}}}\rho }}{1 + d_{{n}}^\alpha}\right)\right].
\end{align}
We focus on the high SNR approximation of (E.1), which is given by
\begin{align}
  R_{n,erg}^{\infty}\approx\log(a_{n}\rho)+\underbrace{\mathbb{E}\left[\log\left(\frac{{{{\left| {h_{{n}}^{k_{{n}}^*}} \right|}^2} }}{1 + d_{{n}}^\alpha}\right)\right]}_{X_3}.
\end{align}
The expectation in $X_3$ can be calculated by using a classical integral identity
\begin{align}
  X_3&=\frac{1}{\ln2}\mathbb{E}\left[\ln \left(\frac{{{{\left| {h_{{n}}^{k_{{n}}^*}} \right|}^2}}}{1 + d_{{n}}^\alpha}\right)\right] \nonumber\\
  &=\frac{1}{\ln2}\int_0^\infty\left(1-F_{X_n}(e^y)\right)dy-\int_0^\infty F_{X_n}(e^{-y})dy,
\end{align}

where $X_n$ denotes the effective channel gain from the BS to the near user after FAS port selection and path-loss attenuation, while $F_{X_n}(\cdot)$ represents the corresponding CDF.
 Applying Gaussian-Laguerre quadrature to the above equation and substituting (A.6) into (E.3). This yields the desired result, which concludes the proof.

 \section*{Acknowledgements}
The collaboration reflected in this article was limited to open scholarly co-authorship. No non-public datasets, controlled technology, proprietary source code, unpublished project materials, infrastructure access, or intellectual property rights were transferred or made available through this collaboration. The listed affiliations do not imply institutional endorsement, sponsorship, project partnership, or participation in any related research project.

\begin{IEEEbiography}[{\includegraphics[width=1in,height=1.25in,clip,keepaspectratio]{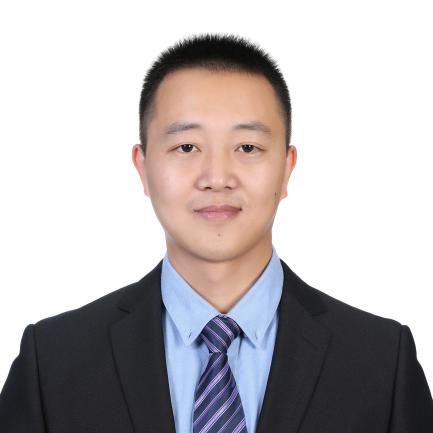}}]{Xinwei Yue }  (Senior Member, IEEE)
received the Ph.D. degree in communication and information system from Beihang University (BUAA), Beijing, China, in 2018. He has been a Full Professor with the College of Information and Communication Engineering, Beijing Information Science \& Technology University (BISTU), Beijing, since July 2024, where he was an Associate Professor from 2019 to 2024.

His research interests include 6G networks, non-orthogonal multiple access, flexible antenna (RIS, PASS, and FAS), physical layer security, near field communications,  and satellite communication beam hooping. He was list as one of the World Top 2\% Scientists in 2023/2024/2025. He received the 17th Beijing Youth Excellent Science and Technology Paper Award in 2024. He received the Exemplary Reviewer of the \textsc{IEEE Wireless Communications Letters}, the \textsc{IEEE Communication Letters} and the \textsc{IEEE Transactions on Communications} in 2024, 2022 and 2019. He is serving as an Editor for IEEE System Journal, IEEE Open Journal of the Communications Society, Physical Communication, Journal of Information and Intelligence, KSII Transactions on Internet and Information Systems, and IET Networks, also serving as a TPC Member for IEEE VTC 2025-Spring, IEEE ICC 2026 and IEEE GLOBECOM 2026. 
\end{IEEEbiography}

\begin{IEEEbiography}[{\includegraphics[width=1in,height=1.25in,clip,keepaspectratio]{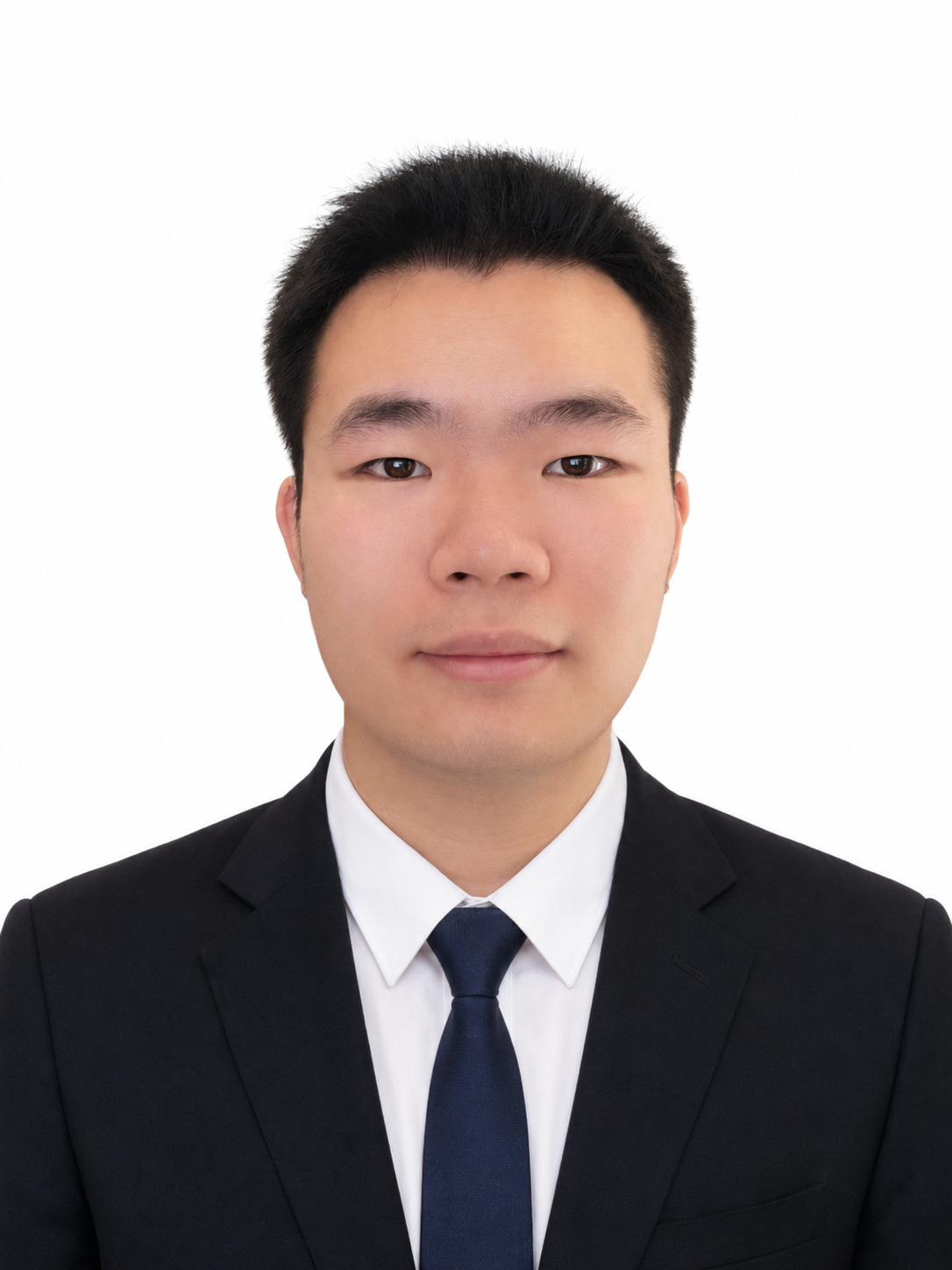}}]{Binfan Yang } (Graduate Student Member, IEEE)Binfan Yang received the B.S. degree from China Jiliang University, Hangzhou, China, in 2024. He is currently pursuing the M.S. degree with the School of Information and Communication, Beijing Information Science and Technology University (BISTU), Beijing, China.\\ His research interests include 6G wireless communications, fluid antenna systems, reconfigurable intelligent surfaces, and non-orthogonal multiple access.
\end{IEEEbiography}

\begin{IEEEbiography}[{\includegraphics[width=1in,height=1.25in,clip,keepaspectratio]{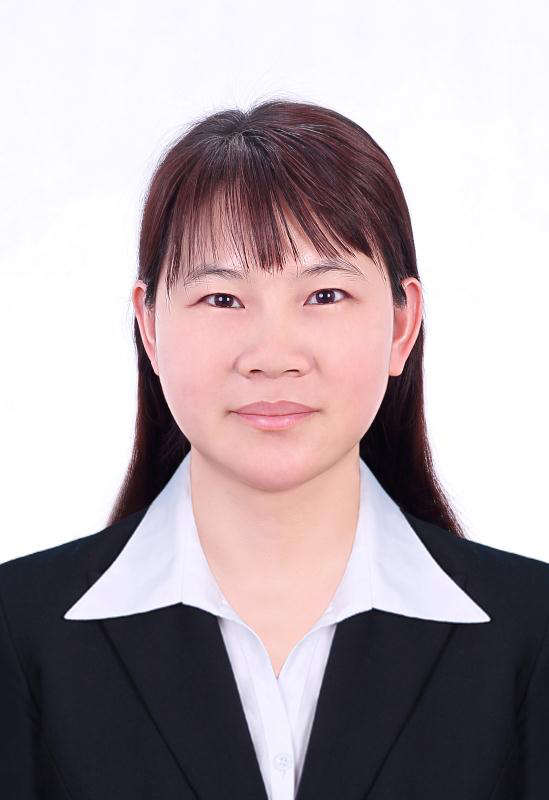}}]{ Xianli Gong } (Member, IEEE) received the Ph.D. degree from the School of Electronic and Information Engineering, Beihang University(BUAA), Beijing, China, in 2023. She is currently a Lecturer with the School of Information Engineering, North China University of Water Resources and Electric Power(NCWU), Zhengzhou, China.\\
Her research interests include B5G/6G wireless networks, non-orthogonal multiple access (NOMA), reconﬁgurable intelligent surface (RIS/IRS), multiple-input multiple-output (MIMO), and joint communication, sensing, and computation.

\end{IEEEbiography}

\begin{IEEEbiography}[{\includegraphics[width=1in,height=1.25in,clip,keepaspectratio]{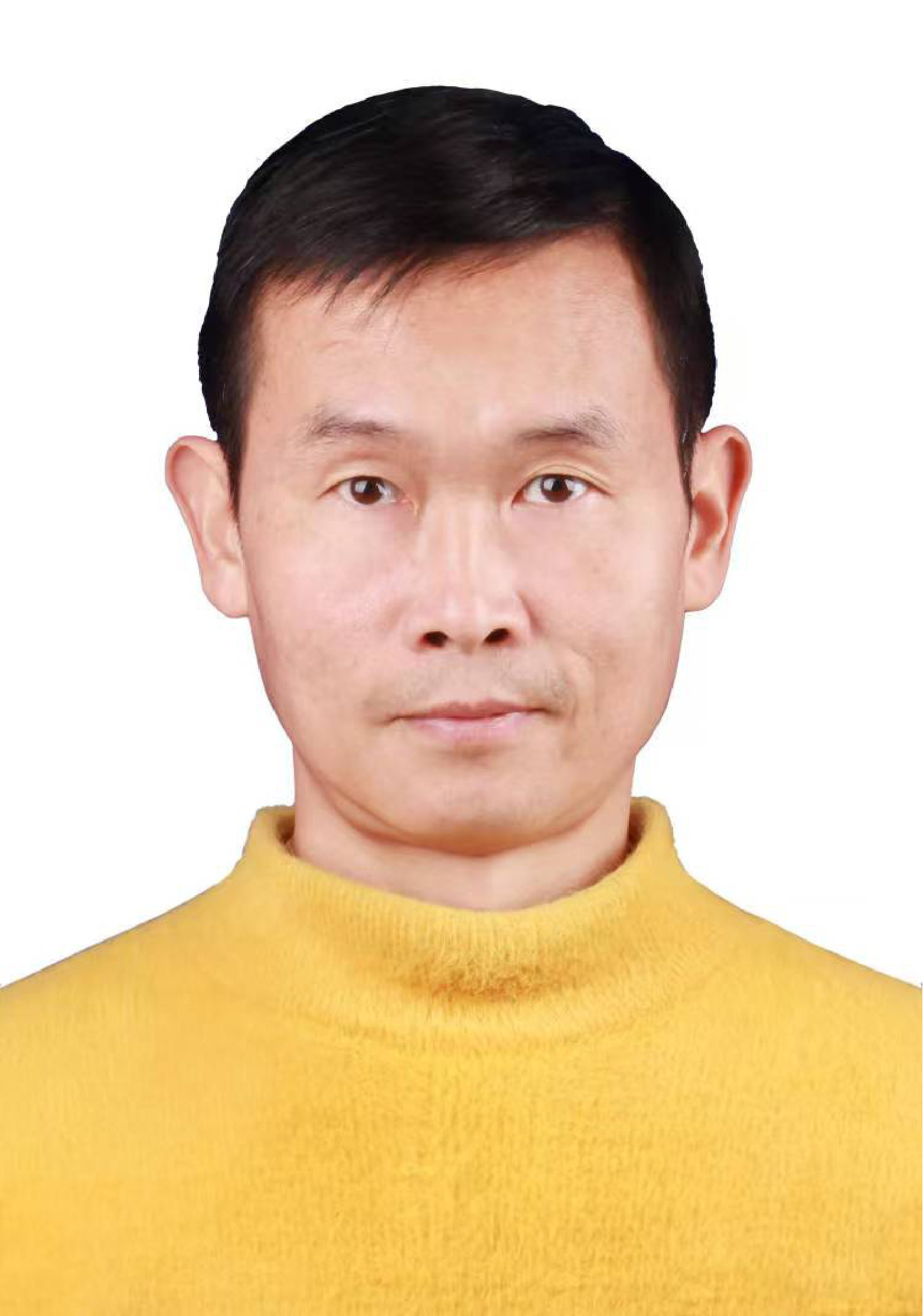}}]
{Hongxu Jin } received the Ph.D. degree in communication and information system from Beihang University (BUAA), Beijing, China, in 2020. He is currently an Assistant Professor with the School of Information Engineering, Zunyi Normal University, Zunyi. 

His research interests include B5G/6G networks, coding, intelligence communications \& algorithm,image processing, computer vision, object detection and recognition, artificial intelligence, and machine learning. 
\end{IEEEbiography}
\begin{IEEEbiography}[{\includegraphics[width=1in,height=1.25in,clip,keepaspectratio]{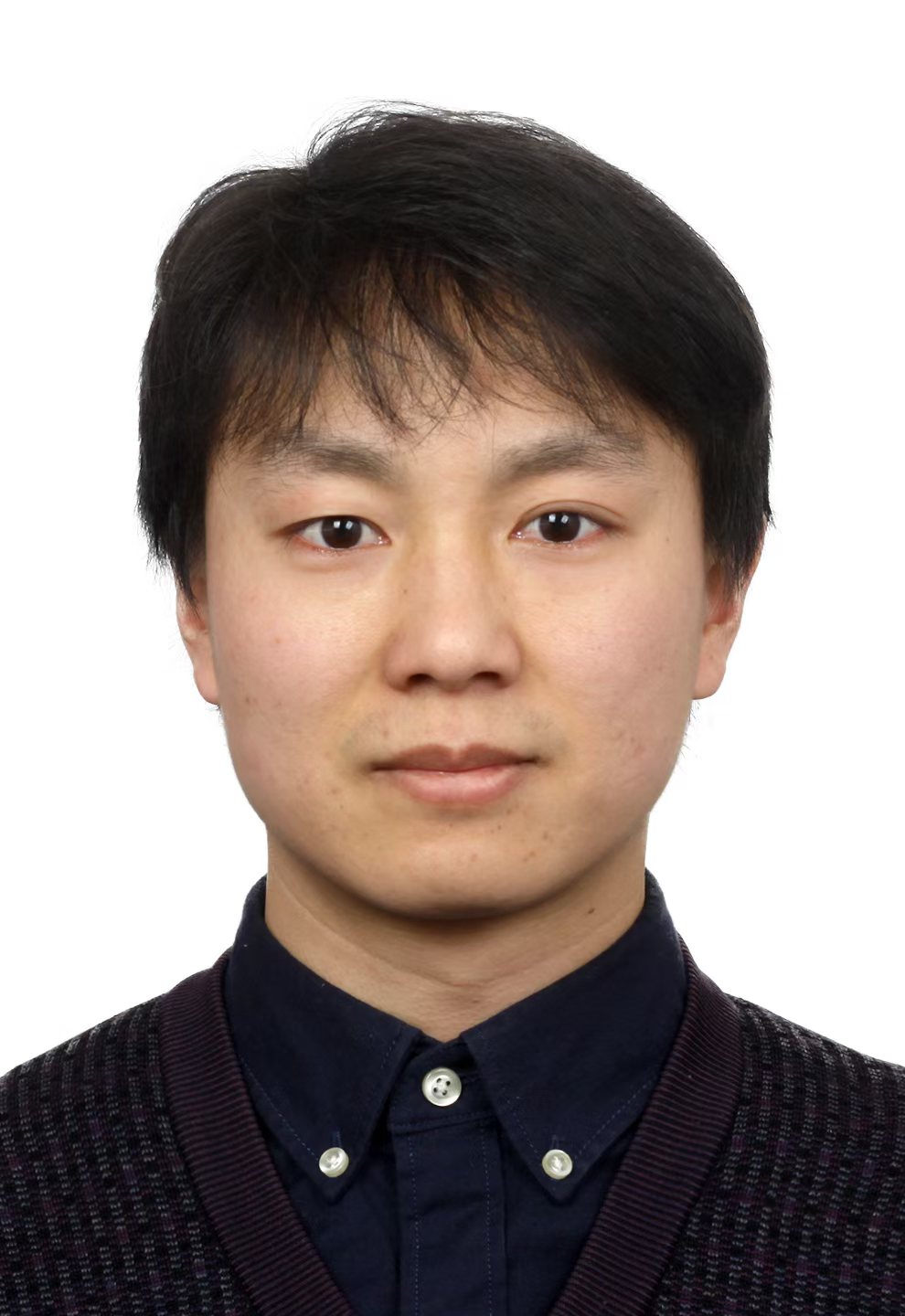}}]
{Peng Yang } (Member, IEEE) received the Ph. D degree in Signal and Information Processing in 2018 from Beihang University. From 2019 to 2021, he was a Post-Doctoral Research Fellow with Singapore University of Technology and Design (SUTD), Singapore. Since 2021, he has been with Beihang University, where he is currently an Associate Professor. \\
His current research topics include airborne communications and networking, network intelligence, network slicing, URLLC, and airborne video transmission.
\end{IEEEbiography}

\begin{IEEEbiography}[{\includegraphics[width=1in,height=1.25in,clip,keepaspectratio]{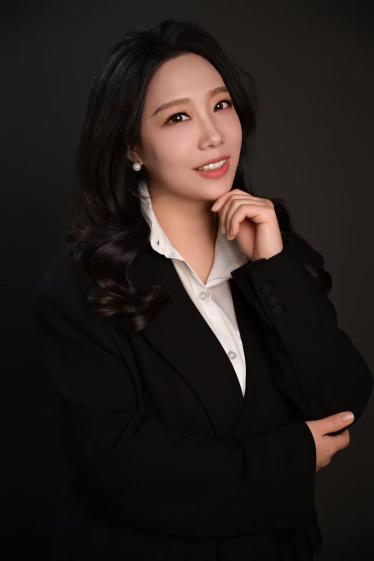}}]{Chunyu Pan } (Member, IEEE)  received the Ph.D. degree in information and communication engineering from the Beijing University of Posts and Telecommunications (BUPT), Beijing, China, in 2019. She is currently an Associate Professor with the School of Information and Communication Engineering, Beijing Information Science and Technology University (BISTU), Beijing, China. \\
Her research interests include 6G communications, cell-free UAV Networks, low-altitude intelligent network, integration of communication, sensing, and computing, artificial intelligence, and convex optimization. She was a Technical Program Committee (TPC) member or reviewer for IEEE ICC 2023, IEEE VTC 2023 Fall, IEEE VTC 2025, IEEE iThings 2023, IEEE VTC 2024 Fall, and INFOCOM 2025. She is also a member of the Program Committee (PC) for ATC 2024. She was also a Workshop Chair with international conferences NCIC 2024/2025 and ICFEICT 2024/2025. At the NCIC 2024 conference, she was honored with the Best Workshop Chair Award and the Best Paper Award.
\end{IEEEbiography}

\begin{IEEEbiography}[{\includegraphics[width=1in,height=1.25in,clip,keepaspectratio]{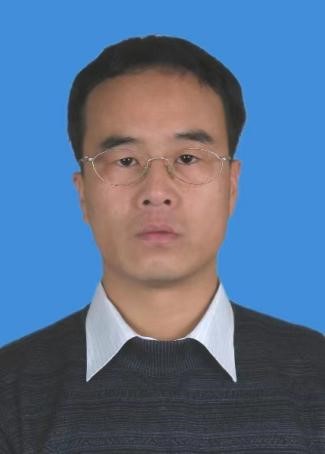}}]{Zhiping Lu } is a division manager of State Key Laboratory of Wireless Mobile Communications (CICT), Beijing, China. He is currently pursuing Ph.D. degree in communication and information systems with the School of Information and Communication Engineering, Beijing University of Posts and Telecommunications.
\end{IEEEbiography}

\end{document}